\documentclass[reprint,superscriptaddress,amsmath,amssymb,aps,prd,
nofootinbib,longbibliography,floatfix,raggedbottom]{revtex4-2}
\usepackage{graphicx}
\usepackage{xcolor}
\newcommand{\RoundEdit}[1]{#1}
\newcommand{\RoundInk}{black!70}
\usepackage{array}[=2016-10-06]
\usepackage{dcolumn}
\usepackage{bm}
\usepackage{tikz}
\usetikzlibrary{arrows.meta,calc,decorations.pathreplacing}
\usepackage{microtype}
\usepackage{xurl}
\usepackage{hyperref}
\hypersetup{hidelinks}
\graphicspath{{figures/}}

\newcommand{\net}{\mathcal{G}_{\mathrm{GB}}}

\begin{document}
\title{Joint Bayesian inference of massive black-hole binaries and instrumental
noise
with learned Galactic foreground subtraction}
\author{Dingkai Zhang}
\affiliation{International Centre for Theoretical Physics Asia-Pacific
(ICTP-AP), University of Chinese Academy of Sciences (UCAS), Beijing, China}
\affiliation{Taiji Laboratory for Gravitational Wave Universe
(Beijing/Hangzhou), University of Chinese Academy of Sciences (UCAS), Beijing,
China}
\affiliation{School of Physics, South China Normal University, Guangzhou 510006,
China}
\author{He Wang}
\email{hewang@ucas.ac.cn}
\affiliation{International Centre for Theoretical Physics Asia-Pacific
(ICTP-AP), University of Chinese Academy of Sciences (UCAS), Beijing, China}
\affiliation{Taiji Laboratory for Gravitational Wave Universe
(Beijing/Hangzhou), University of Chinese Academy of Sciences (UCAS), Beijing,
China}
\author{Minghui Du}
\email{duminghui@imech.ac.cn}
\affiliation{Center for Gravitational Wave Experiment, National Microgravity
Laboratory, Institute of Mechanics, Chinese Academy of Sciences, Beijing 100190,
China}

\begin{abstract}
The Galactic-binary foreground can shift the inferred masses and spins of
high-signal-to-noise massive black-hole binaries (MBHBs) and bias the
instrumental-noise spectrum inferred from the same millihertz data. Joint
inference must account for both the extra spectral power and the coherent
overlap of the foreground with the merger waveform. We use a convolutional network trained on synthetic
Galactic populations to estimate the aggregate complex foreground in one year
of simulated Taiji data. During adaptation, the network updates a shared
foreground estimate from the residual after subtracting an MBHB template.
With this estimate fixed, we jointly sample the MBHB and instrumental-noise
parameters and marginalize over smooth spectral corrections. For a
representative merger, ignoring the foreground shifts the mass ratio and
aligned spins by up to $12\sigma$
and drives both noise amplitudes to their upper prior bounds. The
foreground-aware analysis gives source marginals close to the foreground-free
reference and recovers both noise amplitudes within $1.9\sigma$. Using the
same reference foreground, we calibrate credible intervals on 32 injections
and test them on 16 independent injections. At $68\%$ credibility, the
empirical coverage for both noise amplitudes and all five intrinsic MBHB
parameters is consistent with the nominal level. The $95\%$ chirp-mass
intervals contain the injected value in 13 of 16 cases. A fixed residual-power
calibration transfers imperfectly to perturbed Galactic populations.
Estimating the aggregate complex foreground could support targeted merger
and detector-noise analyses and provide a foreground component for future
Taiji global fits.
\end{abstract}
\maketitle

\section{INTRODUCTION}
\label{sec:intro}

Space-based gravitational-wave (GW) observatories, including the Laser Interferometer
Space Antenna (LISA) \cite{LISA2017,Colpi2024LISA}, Taiji \cite{HuWu2017Taiji,Ruan2020Taiji}, and TianQin \cite{Luo2016TianQin}, will
observe the millihertz band, where many signals overlap in time and frequency.
The most numerous sources in this band are the $\mathcal{O}(10^7)$ Galactic compact
binaries (GBs), mostly double white dwarfs \cite{Nelemans2001,Korol2017}. Of these, $\mathcal{O}(10^4)$ will be bright enough to 
be resolved individually, while the remainder form an anisotropic confusion foreground that exceeds the instrumental 
noise between roughly $0.3$ and $3\,\mathrm{mHz}$ \cite{Timpano2006,CornishRobson2017,RobsonCornishLiu2019,Karnesis2021}. Massive 
black-hole binaries (MBHBs) merge in the same band, and their inspiral-merger-ringdown waveforms carry precise information on 
the redshifted masses, spins, luminosity distance, and sky position
\cite{Katz2020BBHx,Marsat2021}. Measuring these parameters accurately requires separating the 
MBHB signal from the instrumental noise and from the Galactic foreground.

In a joint analysis of source and noise, a foreground that is unmodeled or
imperfectly subtracted causes two problems. First, GB power left in the data
contaminates periodogram estimates of the instrumental power spectral
density (PSD). This biases the inferred test-mass acceleration and
optical-metrology noise amplitudes and distorts the noise weighting of the
matched filter. Second, any residual foreground that projects onto the tangent
space of the MBHB template shifts the inferred source parameters
\cite{Antonelli2021}. For high signal-to-noise ratio (SNR) sources such as
MBHBs, even small coherent residuals can exceed the narrow statistical width of
the posterior \cite{CutlerVallisneri2007}. Joint inference therefore depends on modeling the residual noise spectrum
and controlling coherent subtraction errors in the signal band.

Bayesian global fits infer resolvable sources and instrumental noise jointly
\cite{CornishCrowder2005,CrowderCornish2007BAM,Littenberg2020GBMCMC}.
Implementations include GLASS, the GPU-accelerated Erebor pipeline, the
modular Gee-Moo pipeline, and the transdimensional sampler samsara++
\cite{LittenbergCornish2023,Katz2024Erebor,Deng2025GeeMoo,DallArmi2026Samsara}.
Efficient catalog inference has also been demonstrated using sequential
parallel searches and localized likelihood evaluations
\cite{Strub2024,Li2026FreeBin}.

Amortized inference also addresses source extraction. Recent studies estimate
neural posteriors for one or two GBs \cite{Delmond2026NPE}, infer source
multiplicity and individual parameters with SlotFlow-GB
\cite{Houba2026SlotFlowGB}, and use flow matching to learn joint posteriors for
multiple overlapping GBs \cite{SartorMentasti2026Flow}. Neural estimates of the
number of sources above a detection threshold have also been used to guide
nested sampling \cite{Liang2026Foreground}. Related work infers Galactic
population hyperparameters from strain or spectral summaries
\cite{Srinivasan2025Bypass,DeSanti2026Foreground} or introduces hierarchical
population priors in global fits \cite{Criswell2026PELARGIR}. Other
simulation-based methods target low-latency MBHB alerts
\cite{Srinivasan2026TRUFFLE} and stochastic component separation in LISA
cross-spectral data \cite{Cuceu2026Simformer}.

For a specified merger, foreground contamination enters the inference in
two ways. Foreground power affects the covariance used to weight the
MBHB likelihood, and the complex foreground in the particular observation
contributes coherently to the waveform residual. A stochastic foreground
covariance describes the spectral contribution \cite{Du2026CorrelatedForeground}.
Coherent subtraction requires an estimate of the aggregate complex foreground
in the analysis channels. We therefore target the sum of the Galactic-binary
signals as the nuisance contribution in the joint analysis of the merger and
instrumental noise.

We build on a foreground predictor developed for instrumental-noise
characterization in Taiji simulations \cite{ZhangWang2026RAA}. The convolutional
network estimates the total complex GB foreground, including contributions
from resolvable and unresolved binaries, in one-year Taiji time-delay
interferometry (TDI) $A/E$ data \cite{Du2026TDCII}. It applies the same weights
to each spectral segment and is trained on simulations drawn from a
conditional normalizing flow (CNF) fitted to the Taiji Data Challenge II
(TDC II) catalog \cite{Du2026TDCII,Ren2023TDC}.

In the joint analysis, the network receives the data after subtraction
of a selected MBHB template. The choice of template affects the foreground
estimate, and foreground subtraction affects the likelihood for both the
source and instrumental noise. We alternate selected foreground updates with
steps of a 25-dimensional Markov chain Monte Carlo (MCMC) analysis of one-year
Taiji TDI-2.0 data. Its parameters comprise eleven MBHB parameters, two
instrumental-noise amplitudes, and twelve cubic-spline coefficients for smooth
spectral discrepancies. Posterior summaries use samples drawn with the
foreground estimate held fixed.
Figure~\ref{fig:data-overview} illustrates foreground subtraction in a simulated Taiji $A$ channel.

We assess parameter recovery and uncertainty calibration in local analyses of
high-SNR injections. Simulated LISA analyses with PyCBC have found shifts in
MBHB mass and spin posteriors in the presence of a Galactic foreground
\cite{Weaving2024PyCBC}. For our representative Taiji injection, omitting the
foreground shifts the mass ratio and aligned spins by $\sim 11\text{--}12\sigma$
and pushes both noise amplitudes to their upper prior bounds. The foreground-aware analysis gives source marginals
close to those of an idealized foreground-free analysis and recovers both
noise amplitudes within $1.9\sigma$. We then quantify the local coupling between waveform variations and the
foreground estimate and test empirical corrections to credible intervals using
independent sources.
Controlled perturbations of the Galactic population test whether the calibration
of residual power transfers to different foreground populations.

The paper is organized as follows. Section~\ref{sec:setup} describes the simulated Taiji data, unequal-arm TDI-2.0
response, and foreground predictor. Section~\ref{sec:jointmethod} defines the
25-dimensional likelihood, foreground update schedule, and spline model for the
residual spectral covariance. Section~\ref{sec:example} compares joint source
and noise posteriors for the representative binary with foreground-blind and
foreground-free controls, and quantifies the coupling between waveform changes
and the foreground estimate. Section~\ref{sec:validation} tests uncertainty
calibration across independent sources and noise realizations.
Section~\ref{sec:generalization} examines transfer to perturbed Galactic
populations and noise configurations. Section~\ref{sec:discussion} summarizes
the implications for parameter inference and phase coherence, the limitations
of the analysis, and possible integration with global-fit methods. Appendices~\ref{app:sampling} and~\ref{app:posterior-summaries} give the
sampling configurations and posterior summaries, respectively.
Appendix~\ref{app:calibration-pilot} gives the full posterior comparison for the
calibration pilot.

\section{SIMULATED DATA AND FOREGROUND MODEL}
\label{sec:setup}

\subsection{Simulated observation}
\label{sec:noisemodel}

We consider a continuous one-year Taiji observation of duration
$T_{\mathrm{obs}} = 3.154 \times 10^7\,\mathrm{s}$ with a sampling interval of
$\Delta t = 15\,\mathrm{s}$. All frequency-domain analyses use the one-sided
frequency grid with resolution
$\Delta f = T_{\mathrm{obs}}^{-1} \simeq 3.171 \times 10^{-8}\,\mathrm{Hz}$. In
each channel $c \in \{A, E\}$, the data are modeled as the sum
\begin{equation}
 d_c(f) = h_c(f; \theta_*) + g_c(f) + n_c(f),
 \label{eq:data}
\end{equation}
where $h_c(f; \theta_*)$ is the MBHB signal with injected parameters $\theta_*$,
$g_c(f)$ is the aggregate GB foreground, and $n_c(f)$ is the instrumental noise
realization.

The detector response is computed with second-generation time-delay
interferometry (TDI-2.0) for unequal arm lengths derived from a numerically
integrated Taiji orbit
\cite{TintoArmstrong1999,TintoDhurandhar2021,Vallisneri2005}. From the Michelson
combinations $(X, Y, Z)$ we form the quasi-orthogonal science channels
\cite{Prince2002}
\begin{equation}
 A = \frac{Z - X}{\sqrt{2}}, \qquad E = \frac{X - 2Y + Z}{\sqrt{6}},
 \label{eq:AE}
\end{equation}
and omit the signal-insensitive $T$ channel throughout.

The instrumental noise is described by two amplitude parameters, the
test-mass acceleration noise $A_{\mathrm{acc}}$ and the optical-metrology
(readout) noise $A_{\mathrm{oms}}$, with injected (design) values
\begin{align}
 A_{\mathrm{acc}} &= 3\times10^{-15}\,\mathrm{m\,s^{-2}\,Hz^{-1/2}},\nonumber\\
 A_{\mathrm{oms}} &= 8\times10^{-12}\,\mathrm{m\,Hz^{-1/2}}.
 \label{eq:truenoise}
\end{align}
The corresponding one-sided PSDs of the $A$ and $E$ channels,
$S_A(f;A_{\mathrm{acc}},A_{\mathrm{oms}})$ and
$S_E(f;A_{\mathrm{acc}},A_{\mathrm{oms}})$, are computed analytically for
the unequal-arm TDI-2.0 combinations with the \texttt{Triangle} simulation
toolkit released alongside TDC II \cite{Du2026TDCII,TriangleCode}.
Instrumental-noise realizations are drawn directly in the frequency domain.
Writing $f_k$ for the discrete Fourier frequency with bin index $k$, we draw
\begin{equation}
 \tilde n(f_k)=[x_k+iy_k]\sqrt{\frac{S(f_k)}{4\Delta f}},
 \quad x_k,y_k\sim\mathcal{N}(0,1),
 \label{eq:psdconvention}
\end{equation}
which reproduces the one-sided periodogram convention
$\mathbb{E}\bigl[2\Delta f\,|\tilde n(f_k)|^2\bigr]=S(f_k)$.

The reference Galactic foreground $g_c(f)$ is generated from the TDC II catalog,
which contains approximately $4.5 \times 10^7$ Galactic binaries
\cite{Du2026TDCII,Ren2023TDC}. We compute the frequency-domain waveform of each
binary with the GPU-accelerated GBGPU package
\cite{CornishLittenberg2007FastGB,Katz2022GBGPU}, using the same unequal-arm
TDI-2.0 response, and sum all sources, resolvable and unresolved, into one
foreground realization. The validation tests in Sec.~\ref{sec:validation} keep
this realization and vary the MBHB injections and noise realizations. The
generalization tests in Sec.~\ref{sec:generalization} replace it with
independent population realizations.

\begin{figure*}[tb]
  \centering
  \includegraphics[width=\linewidth]{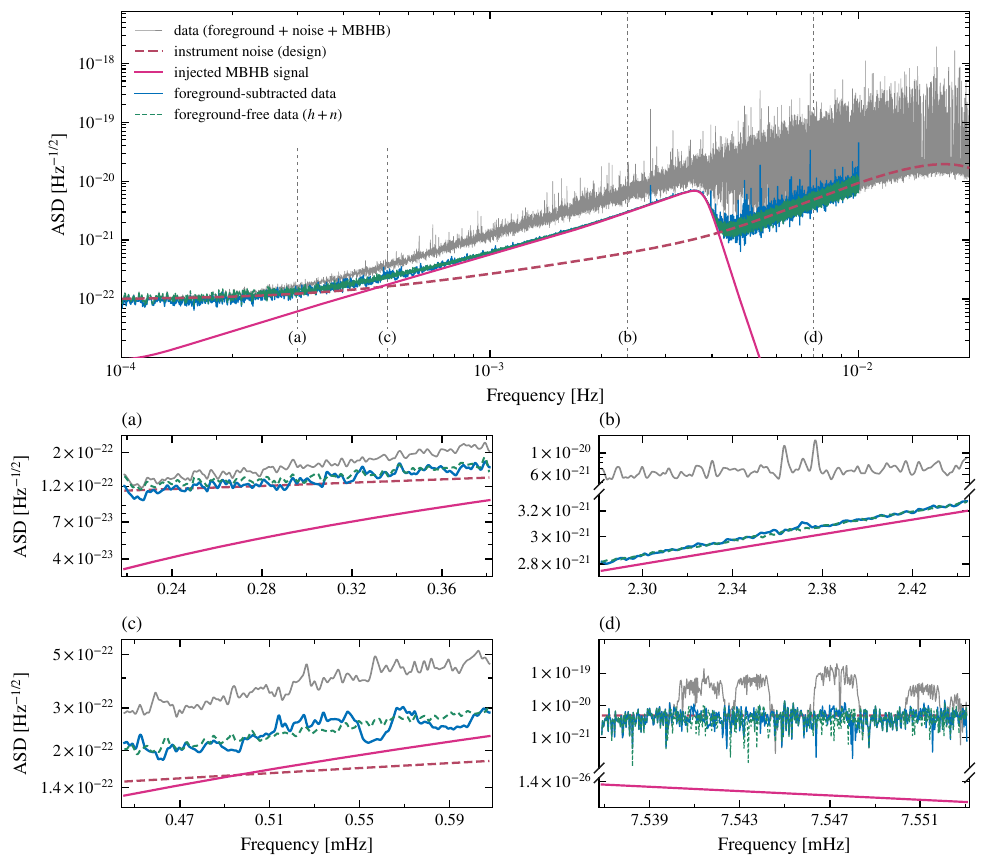}
  \caption{\label{fig:data-overview}%
  Amplitude spectral densities (ASDs) for an illustrative MBHB in one year of
simulated Taiji $A$-channel data. The injection is distinct from that in
Table~\ref{tab:injection} and has matched-filter SNR $\rho_A\simeq2.16\times10^3$
over $[10^{-5},10^{-2}]\,\mathrm{Hz}$ with the design noise PSD.
Gray shows the input $d=h+g+n$, blue the subtracted data $d-\hat g$, and green
dashes the foreground-free reference $h+n$ for the same injection and noise
realization. Magenta shows $h$ alone, and red dashes show the design
instrumental-noise ASD. The network estimates $\hat g$ from $g+n$.
For display, the gray, blue, and green curves add the MBHB power to the
respective background powers on the foreground frequency grid.
The overview uses 16-bin power averages for the combined spectra. Blue and
green span $[10^{-4},10^{-2}]\,\mathrm{Hz}$, and vertical dashed lines mark the
window centers. Panels (a)--(c) show 5,120-bin windows with Gaussian power
smoothing of the combined spectra (24-bin standard deviation). Panel (d)
shows 512 unsmoothed bins. The ASD axes are broken in (b) and (d). The design
noise in (b) lies below the plotted range.
  }
\end{figure*}

The overview in Fig.~\ref{fig:data-overview} shows the relative contributions
of the Galactic foreground, an MBHB signal, and instrumental noise in a
simulated Taiji $A$ channel.

\subsection{MBHB waveform and representative injection}
\label{sec:mbhbinj}

The MBHB signal $h_c(f; \theta)$ is computed with the aligned-spin IMRPhenomD
waveform model
\cite{Husa2016PhenomD1,Khan2016PhenomD2}. The waveform is generated in the
frequency domain with the BBHx package and projected through the unequal-arm
TDI-2.0 response \cite{Katz2020BBHx,Marsat2021}. Each system is described by
eleven parameters: the detector-frame (redshifted) chirp mass $\mathcal{M}_c$,
mass ratio $q$, dimensionless aligned spin components $(\chi_{1z}, \chi_{2z})$,
coalescence time $t_c$ measured from the start of the observation, coalescence
phase $\phi_c$, luminosity distance $D_L$, inclination cosine $\cos\iota$,
ecliptic longitude $\lambda$, ecliptic-latitude sine $\sin\beta$, and
polarization angle $\psi$.
Table~\ref{tab:injection} lists the parameters of the representative injection
analyzed in Sec.~\ref{sec:example}.

\begin{table}[tb]
\caption{\label{tab:injection}Representative MBHB injection.}
\begin{ruledtabular}
\begin{tabular}{lc}
Parameter & Value \\
\colrule
Chirp mass $\mathcal M_c/M_\odot$ & $1.2873465\times10^6$ \\
Mass ratio $q$ & $0.31$ \\
Aligned spins $(\chi_{1z},\chi_{2z})$ & $(0.684271,-0.217493)$ \\
Coalescence time $t_c/\mathrm{d}$ & $146.327$ \\
Luminosity distance $D_L/\mathrm{Gpc}$ & $5.42873$ \\
Coalescence phase $\phi_c$ & $3.748219$ \\
Inclination cosine $\cos\iota$ & $0.642208$ \\
Ecliptic longitude $\lambda$ & $4.621857$ \\
Ecliptic-latitude sine $\sin\beta$ & $0.373347$ \\
Polarization $\psi$ & $2.194376$ \\
\end{tabular}
\end{ruledtabular}
\end{table}

\subsection{Population-trained foreground predictor}
\label{sec:predictor}

To estimate and subtract the Galactic foreground without resolving individual
binaries, we trained a network $\mathcal{G}_{\mathrm{GB}}$. Here we summarize only the aspects relevant to the
joint analysis. The network was trained on GB
populations drawn from a conditional normalizing
flow fitted to the TDC II catalog \cite{ZhangWang2026RAA}. Each population was converted into TDI-2.0
$A/E$ spectra and added to an independent noise realization. The flows serve
only to generate training populations. At inference time, the network predicts
the complex foreground of all binaries, resolvable and unresolved, directly from
the input spectrum.

The network $\mathcal{G}_{\mathrm{GB}}$ is a one-dimensional convolutional
encoder-decoder with a fixed input length. The same weights are applied to every
512-bin spectral segment ($\approx 1.62 \times 10^{-5}\,\mathrm{Hz}$ per
segment). Each channel of a complex two-channel input segment $v_c(f_k)$ is
normalized by its mean modulus over the segment,
\begin{equation}
 \begin{aligned}
 \nu_c &= \frac{1}{512} \sum_{k \in \mathrm{segment}} \vert{}v_c(f_k)\vert{},\\
 \bar{v}_c(f_k) &= \frac{v_c(f_k)}{\nu_c},
\end{aligned}
 \label{eq:norm}
\end{equation}
and the result is packed into a four-channel real-valued tensor
$[\Re\bar{v}_A,\allowbreak \Im\bar{v}_A,\allowbreak \Re\bar{v}_E,\allowbreak \Im\bar{v}_E]$.
The network returns the normalized foreground in the same format, which is
multiplied by $\nu_c$ to restore physical units. The network operates on both quadratures of the $A$ and $E$ spectra and returns
a complex foreground estimate. Subtraction is therefore sensitive to phase.

The noise-characterization analysis of Ref.~\cite{ZhangWang2026RAA} applies
$\mathcal{G}_{\mathrm{GB}}$ to data containing Galactic binaries and
instrumental noise. In the joint analysis, we supply a template-subtracted
residual $v_c(f\mid\theta_u)=d_c(f)-h_c(f;\theta_u)$, where $\theta_u$ is the
source parameter vector selected for a foreground update. Each update can
therefore change both the normalization $\nu_c$ and the predicted foreground.
How the network responds to imperfect template subtraction is quantified in
Sec.~\ref{subsec:template-absorption}.

\subsection{Full-band assembly via overlap-discard windowing}
\label{sec:overlapdiscard}

We apply the 512-bin network in sliding windows to construct a foreground
estimate across the analysis band. To suppress convolutional edge artifacts, we discard 51 bins (about $10\%$)
from each edge of every output window and retain the central 410 bins.
Successive windows are offset by 410 bins so that the retained predictions
cover the band continuously. At the two ends of the band, the
input is padded by reflection.

The likelihood is evaluated over $[10^{-5}, 10^{-2}]\,\mathrm{Hz}$, but the
network subtraction is applied only over $[10^{-4}, 10^{-2}]\,\mathrm{Hz}$.
Below $10^{-4}\,\mathrm{Hz}$ the foreground estimate is set to zero, because the
Galactic foreground there lies well below the test-mass acceleration noise.

\section{JOINT BAYESIAN INFERENCE}
\label{sec:jointmethod}

We jointly analyze the two-channel $A/E$ data of Eq.~\eqref{eq:data} over the frequency
band $10^{-5} \le f \le 10^{-2}\,\mathrm{Hz}$. The MBHB waveform is described by
the eleven parameters
\begin{equation}
 \begin{aligned}
 \theta = (&\lg \mathcal{M}_c, q, \chi_{1z}, \chi_{2z}, t_c,\\
           &\phi_c, \lg D_L, \cos\iota, \lambda, \sin\beta, \psi),
 \end{aligned}
 \label{eq:source-parameters}
\end{equation}
Here $\lg \equiv \log_{10}$, and $\theta$ denotes the trial source
parameters used to evaluate the likelihood. We use $\theta_u$ for the anchor
selected when refreshing the foreground estimate. Instead of fixing the noise spectrum to a
previously estimated PSD, we sample $\theta$ together with the physical
instru\-mental-noise amplitudes
$\theta_n = (\lg A_{\mathrm{acc}}, \lg A_{\mathrm{oms}})$ and twelve spline
coefficients $\eta$, defined below, which correct the shape of the noise
spectrum. The joint parameter space therefore has 25 dimensions. For each
likelihood evaluation, the template $h_c(f; \theta)$ is generated with BBHx
\cite{Katz2020BBHx} and projected through the unequal-arm TDI-2.0 response along
the numerical Taiji orbit \cite{Du2026TDCII}.

The parameters of physical interest are $(\theta, \theta_n)$. Their marginal
posteriors, conditional on the frozen foreground estimate, are obtained from the MCMC chains by marginalizing over
the twelve spline coefficients $\eta$. Because the splines are sampled jointly,
uncertainty in the shape of the residual spectrum propagates into both $\theta$
and $\theta_n$. Coherent systematic errors in the waveform fit that come from
using a fixed foreground prediction are examined separately in
Secs.~\ref{subsec:template-absorption} and \ref{sec:validation}.

For the representative binary of Sec.~\ref{sec:example}, we use uniform priors
centered on the injected parameters, with ranges of $\pm 0.05$ in
$\lg \mathcal{M}_c$, $\pm 0.05$ in $q$, $\pm 0.25$ in each aligned spin,
$\pm 5 \times 10^{-4}\,\mathrm{d}$ in $t_c$, and $\pm 0.15$ in $\lg D_L$. The angular
parameters span their full physical ranges. The noise amplitudes have uniform
priors over $-14.67 < \lg A_{\mathrm{acc}} < -14.40$ and
$-11.21 < \lg A_{\mathrm{oms}} < -10.98$. This localized prior setup isolates
foreground-induced parameter biases around a detected high-SNR merger rather
than emulating a blind global search. Section~\ref{sec:validation} gives the
prior scaling and initialization rules for the validation campaign.

\subsection{Periodic updates of the foreground estimate}
\label{subsec:cached}

A foreground prediction at every likelihood evaluation would require a separate
network call for every walker and would make the estimate depend on each
trial template. We therefore cache a single foreground estimate that all
walkers share, and update it only at selected steps. At each foreground update, the 
anchor state $\theta_u$ is set to the eleven MBHB parameters of the walker with the 
highest joint log posterior in the current ensemble, evaluated with the previously 
cached foreground estimate. We subtract $h(\theta_u)$ from the data and apply $\mathcal{G}_{\mathrm{GB}}$ 
to the residual to obtain the updated foreground estimate shared by all walkers:
\begin{align}
 v_c(f \mid \theta_u) &= d_c(f) - h_c(f; \theta_u),\\
 \hat{g}_{c,u}(f) &= \mathcal{G}_{\mathrm{GB}}\big[v(\theta_u)\big]_c(f),
 \label{eq:cached-foreground}
\end{align}
where $\mathcal{G}_{\mathrm{GB}}$ is applied over
$[10^{-4}, 10^{-2}]\,\mathrm{Hz}$ with the normalization and overlap-discard
windowing of Sec.~\ref{sec:overlapdiscard}. Between updates, all walkers use the
same cached estimate $\hat{g}_{c,u}$ and evaluate the likelihood of the cleaned
residual
\begin{equation}
 r_c(f \mid \theta) = d_c(f) - h_c(f; \theta) - \hat{g}_{c,u}(f).
 \label{eq:mbhbresid}
\end{equation}

We use the affine-invariant stretch move of \texttt{emcee}
\cite{GoodmanWeare2010,ForemanMackey2013emcee}. During the adaptive stage,
the foreground is refreshed every 15 ensemble steps. In the validation and
population-perturbation runs, updates are enabled through step 4000, after
which the estimate remains fixed. The representative injection uses a
separate fixed-foreground restart (Appendix~\ref{app:sampling}). We use the
final 1500 fixed-foreground steps for posterior summaries in each case.

\begin{figure}[tb]
\centering
\resizebox{\linewidth}{!}{%
\begin{tikzpicture}[
  x=1mm, y=1mm,
  cbox/.style={rounded corners=1.0mm, draw=black!45, line width=0.5pt,
    fill=blue!6, align=center, inner sep=1.6mm, font=\footnotesize},
  carr/.style={-{Latex[length=1.8mm]}, line width=0.6pt, draw=black!70},
  carr-round/.style={carr, draw=\RoundInk}
]
  \node[cbox, text width=26mm] (state) at (11,26)
    {source state $\theta_u$\\[1pt] residual $d - h(\theta_u)$};
  \node[cbox, text width=30mm, fill=magenta!8] (unet) at (61,26)
    {$\net$ (shared cache)\\ $\hat g_u = \net[d - h(\theta_u)]$};
  \node[cbox, text width=21mm] (trial) at (1,8)
    {\RoundEdit{trial parameters}\\[1pt] \RoundEdit{$\theta,\theta_n,\eta$}};
  \node[cbox, text width=56mm] (like) at (49,8)
    {likelihood for $r=d-h-\hat g_u$\\[1pt]
     $\ln\mathcal{L}(d\mid\RoundEdit{\theta},\theta_n,\eta,\hat g_u)$
     (Eq.~\eqref{eq:mbhblike})};
  \draw[carr] (state) -- node[midway, above, font=\footnotesize]{$d-h(\theta_u)$} (unet);
  \draw[carr-round] (trial.east) -- (like.west);
  \draw[carr] (unet.south) -- (unet.south |- like.north)
    node[midway, right, font=\footnotesize]{$\hat g_u$};
  \draw[line width=2.2mm, draw=blue!15, -{Latex[length=3.6mm, width=4.2mm]}]
    (-12,-8) -- (78,-8);
  \node[font=\footnotesize, anchor=south east] at (78,-5.0) {MCMC step};
  \foreach \s in {-12,-9,...,24} {\draw[line width=0.4pt, draw=magenta!70] (\s,-8) -- (\s,-5.6);}
  \draw[line width=0.9pt, draw=magenta!70] (24,-11) -- (24,-4)
    node[above, font=\footnotesize]{freeze at 4000};
  \draw[decorate,decoration={brace,mirror,amplitude=1.6mm}] (-12,-11.5) -- node[below=3mm,
    font=\footnotesize, align=center]{refresh $\hat g_u$ every 15 steps\\ (adaptive burn-in)} (24,-11.5);
  \draw[decorate,decoration={brace,mirror,amplitude=1.6mm}] (24,-11.5) -- node[below=3mm,
    font=\footnotesize, align=center]{$\hat g_u$ fixed: target\\ conditional on frozen estimate} (74,-11.5);
\end{tikzpicture}%
}
\par\smallskip
\includegraphics[width=\linewidth]{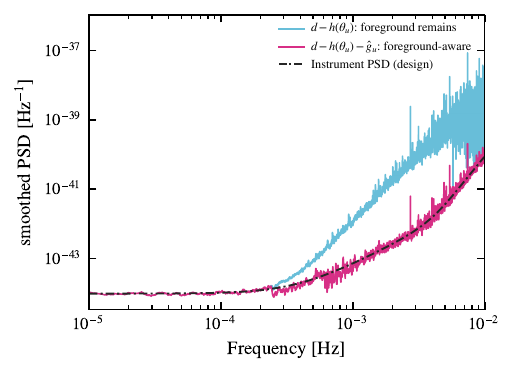}
\caption{\label{fig:inloop-concept}%
Periodic updates of the foreground estimate. In the top panel, the network uses
$d-h(\theta_u)$ at the anchor $\theta_u$ to refresh the shared estimate.
For each trial $\theta$, the likelihood of Eq.~\eqref{eq:mbhblike} uses the
current cached estimate and the trial waveform $h(\theta)$.
The instrumental-noise parameters $\theta_n$ and spline coefficients $\eta$
enter the likelihood through the effective spectral covariance. Middle: the validation-run schedule, with foreground updates every 15 steps
during an adaptive stage of 4000 steps followed by a fixed foreground
(Sec.~\ref{subsec:cached} and Appendix~\ref{app:sampling}). After the freeze,
the sampled posterior is conditional on this fixed estimate and is not
marginalized over the foreground realization. The bottom panel illustrates the type of foreground refresh used during
adaptive burn-in. It shows residual spectra before and after subtraction for a separate
realization. The dark dash-dotted curve shows the design instrumental-noise
spectrum.
}
\end{figure}

Figure~\ref{fig:inloop-concept} illustrates the data flow, the update schedule
used in the validation runs, and an example residual spectrum.

\subsection{Spectral likelihood and discrepancy model}
\label{subsec:likelihood}

To use the full information in the unequal-arm TDI-2.0 data, we write the
likelihood in terms of the $2 \times 2$ Hermitian spectral covariance matrix of
the residual vector $r(f) = (r_A(f \mid \theta), r_E(f \mid \theta))^\top$.
Since the acceleration and readout noise add in power, the instrumental
covariance can be written as a sum of two fixed basis matrices,
\begin{equation}
 \begin{aligned}
 \Sigma(f; \theta_n) &= 10^{2(\lg A_{\mathrm{acc}} - \lg A_{\mathrm{acc}}^{\mathrm{ref}})} B_{\mathrm{acc}}(f)\\
 &+ 10^{2(\lg A_{\mathrm{oms}} - \lg A_{\mathrm{oms}}^{\mathrm{ref}})} B_{\mathrm{oms}}(f),
\end{aligned}
 \label{eq:noise-basis}
\end{equation}
where the Hermitian matrices $B_{\mathrm{acc}}(f)$ and $B_{\mathrm{oms}}(f)$ are
computed once from the analytic unequal-arm model at the reference (design)
amplitudes. This form keeps both the auto-spectra of the two channels and their
complex cross-spectrum,
\begin{equation}
 \Sigma = \begin{pmatrix} S_{AA} & S_{AE} \\ S_{AE}^* & S_{EE} \end{pmatrix}.
 \label{eq:instrumental-covariance}
\end{equation}

Smooth spectral residuals left by the network subtraction can bias the noise
amplitudes $\theta_n$. To absorb them, we apply a covariance transformation
with a separate spline for each channel. For
$c \in \{A, E\}$, the logarithmic correction is a cubic spline with not-a-knot boundary conditions,
\begin{equation}
 \begin{aligned}
 s_c(u; y^c) &= \mathrm{CubicSpline}(\{u_m\}, \{y_m^c\})(u),\\
 u &= \lg f,
\end{aligned}
 \label{eq:joint-spline}
\end{equation}
with $K = 6$ knots $u_m$ spaced uniformly in $\lg f$ over the analysis band.
With the twelve knot values collected in $\eta = \{y_m^A, y_m^E\}_{m=1}^K$, the
effective noise covariance is
\begin{gather}
 \Sigma^{\mathrm{eff}}(f; \theta_n, \eta) = C(f; \eta)\, \Sigma(f; \theta_n)\, C(f; \eta),
 \label{eq:effective-covariance}\\
 C(f; \eta) = \mathrm{diag}\big(10^{s_A(f)/2},\, 10^{s_E(f)/2}\big).
 \label{eq:effective-matrix}
\end{gather}

This congruence transformation rescales the autospectra as
$S_{AA} \mapsto 10^{s_A} S_{AA}$ and $S_{EE} \mapsto 10^{s_E} S_{EE}$ and the
cross-spectrum as $S_{AE} \mapsto 10^{(s_A + s_E)/2} S_{AE}$. A positive diagonal
$C$ maps a Hermitian positive-definite $\Sigma$ to a matrix with the same
properties and leaves the normalized complex coherence
$S_{AE}/\sqrt{S_{AA}S_{EE}}$ unchanged.

We restrict each spline knot value to $\vert{}y_m^c\vert{} \le 0.15$,
corresponding to PSD corrections of $10^{\pm 0.15} \approx [0.7, 1.4]$ at the
knots. We also impose zero-centered amplitude and smoothness penalties,
\begin{equation}
 \begin{aligned}
 \ln \pi(\eta) &= -\frac{1}{2} \sum_{c \in \{A,E\}} \sum_{m=1}^K \left(\frac{y_m^c}{\sigma_y}\right)^2\\
 &- \frac{1}{2} \sum_{c \in \{A,E\}} \sum_{m=1}^{K-1} \left(\frac{y_{m+1}^c - y_m^c}{\sigma_\Delta}\right)^2 + \mathrm{const},
\end{aligned}
 \label{eq:splineprior}
\end{equation}
with $\sigma_y = \sigma_\Delta = 0.05$. This prior pulls the spline correction
toward unity when the noise model fits the residual spectrum. The hard bound at
$\vert{}y_m^c\vert{} = 0.15$ serves as a diagnostic of model mismatch when
unmodeled broadband power exceeds the range of the spline correction.

At each positive-frequency bin, we model the $A/E$ residual vector as a
zero-mean proper complex Gaussian with covariance
$\Sigma^{\mathrm{eff}}(f)/(2\Delta f)$ in the one-sided convention of
Sec.~\ref{sec:setup}. Taking the frequency bins to be independent gives the
joint log-likelihood
\begin{equation}
 \begin{aligned}
 &\ln \mathcal{L}(d \mid \theta, \theta_n, \eta, \hat{g}_u)\\
 &= - \sum_{f} \Big[ 2\Delta f\, r^\dagger(f) \big(\Sigma^{\mathrm{eff}}(f)\big)^{-1} r(f)\\
 &\qquad + \ln \det \Sigma^{\mathrm{eff}}(f) \Big] + \mathrm{const}.
\end{aligned}
 \label{eq:mbhblike}
\end{equation}
We interpolate waveform ratios linearly on a 128-point heterodyne grid
\cite{Zackay2018RelBin,Cornish2010heterodyne}. The term quadratic in the
cleaned data alone and the log-determinant are evaluated on the full
frequency grid.

\section{JOINT PARAMETER RECOVERY}
\label{sec:example}

We first apply the 25-dimensional model to the representative MBHB in
Table~\ref{tab:injection}. We compare the analysis including foreground
subtraction (the foreground-aware analysis) with two 13-dimensional controls, each sampling the eleven MBHB
parameters and two noise amplitudes without the twelve spline coefficients:

\begin{enumerate}
\item a foreground-blind analysis of the same data, which sets
$\hat{g}_c \equiv 0$ and thus measures the bias caused by ignoring the Galactic
foreground; and

\item an idealized foreground-free (oracle) analysis of matching data that
contain only the MBHB signal and instrumental noise ($g_c \equiv 0$), which
gives the precision attainable without the Galactic foreground.
\end{enumerate}

\subsection{MBHB source parameters}
\label{sec:mbhb-recovery}

\begin{figure*}[tb]
 \centering
 \includegraphics[width=0.94\linewidth,height=0.77\textheight,keepaspectratio]{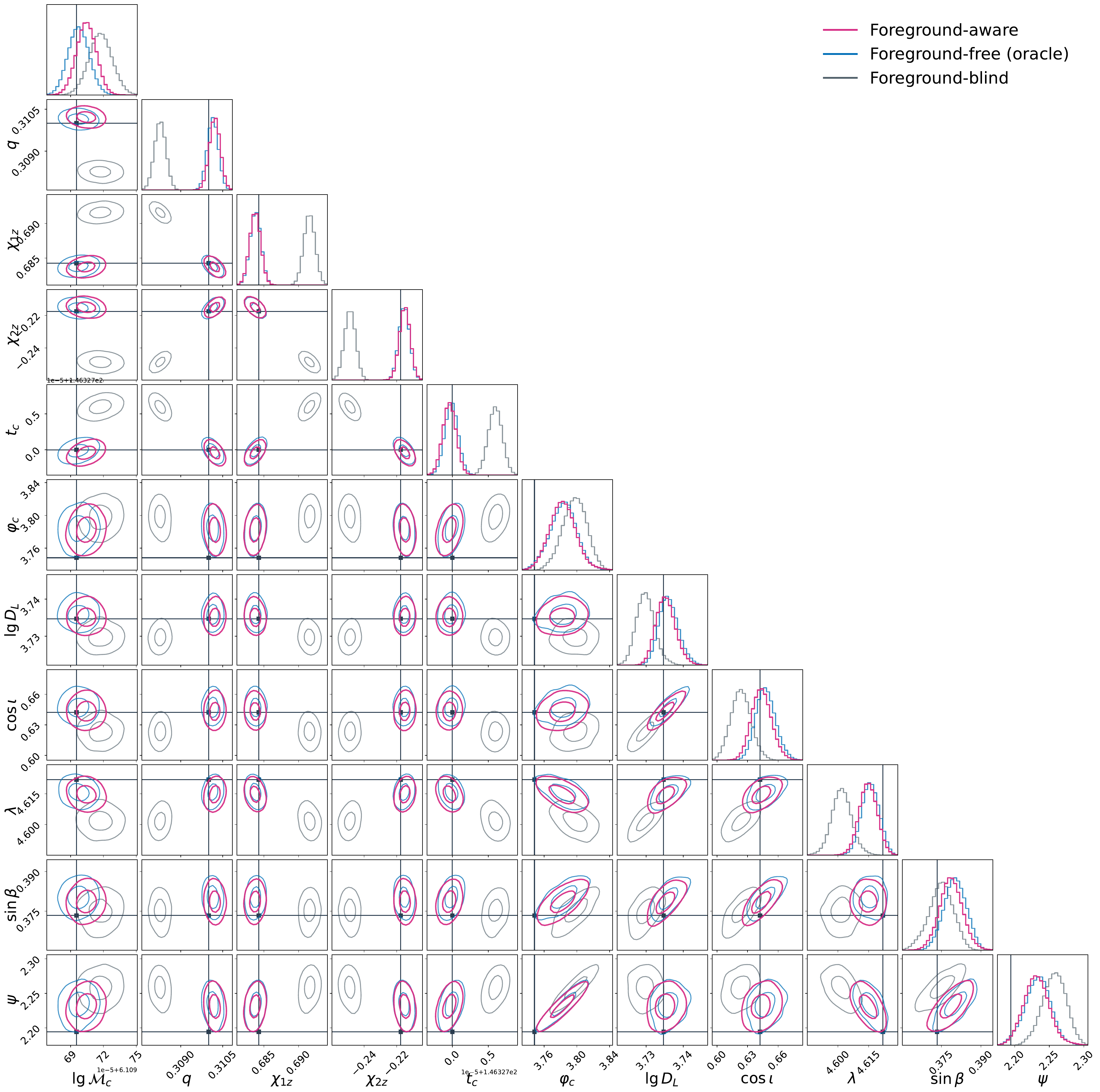}
 \caption{\label{fig:mbhb-corner}Posteriors of the eleven MBHB parameters for
 the representative binary (Table~\ref{tab:injection}): foreground-blind (gray),
 foreground-aware with network subtraction and spline noise corrections
 (magenta), and idealized foreground-free oracle (blue). Black lines mark the
 injected values. The unmodeled foreground shifts the intrinsic parameters by up
 to $\sim 12\sigma$ in the foreground-blind analysis, whereas
 the foreground-aware posteriors closely follow the oracle in all one- and
 two-dimensional marginals.}
\end{figure*}

Figure~\ref{fig:mbhb-corner} compares the marginal posteriors of the eleven MBHB
parameters. Table~\ref{tab:mbhb-recovery} in Appendix~\ref{app:posterior-summaries}
gives the medians and central $68\%$ credible intervals from the analysis with
foreground subtraction, together with offsets from the injection in units of
$\sigma$. The statistical definitions are given in the same appendix.

Omitting the Galactic foreground introduces large systematic biases in the
inferred waveform parameters. In the
foreground-blind analysis, Galactic power that projects onto the template
manifold shifts the mass ratio and both aligned spins by $11\text{--}12\sigma$
(offsets of $-11.15\sigma$, $+11.76\sigma$, and $-11.92\sigma$ for $q$,
$\chi_{1z}$, and $\chi_{2z}$, respectively). The coalescence time is shifted by
$7.2\sigma$,
and the ecliptic longitude and polarization angle by $4.6\sigma$ and $3.9\sigma$, respectively. In
most two-dimensional projections of Fig.~\ref{fig:mbhb-corner}, the
foreground-blind credible contours exclude the injected values. Weaving
\emph{et al.} found shifts in inferred masses and spins in LISA simulations
with PyCBC even when Galactic power was included in the estimated
noise PSD \cite{Weaving2024PyCBC}.

The foreground-aware analysis substantially reduces the offsets and gives
source marginals close to the foreground-free reference. The intrinsic-parameter
offsets are at most $1.51\sigma$ in magnitude, and their $68\%$ credible-interval
widths are $0.92\text{--}1.02$ times those of the oracle. Every foreground-aware
source median lies within $2.3\sigma$ of the injection. The largest
offsets, in the phases $\phi_c$ ($+2.28\sigma$) and $\psi$ ($+2.13\sigma$),
are close to those of the oracle on the same noise realization ($+2.33\sigma$
and $+2.26\sigma$). This suggests that these offsets are largely caused by the
noise realization.

In physical units, the conditional posterior of this loud merger constrains the
detector-frame chirp mass to a fractional precision of
$\sim 1.9 \times 10^{-5}$. The mass ratio and the primary and secondary aligned
spins have $1\sigma$ uncertainties of $1.4 \times 10^{-4}$, $5.9 \times 10^{-4}$,
and $2.4 \times 10^{-3}$, respectively. The central $68\%$ credible interval
for the coalescence time has a half-width of $0.067\,\mathrm{s}$. The luminosity distance is
$D_L = 5.435^{+0.031}_{-0.029}\,\mathrm{Gpc}$, a fractional precision of
$0.55\%$ (the injected value is
$5.429\,\mathrm{Gpc}$). The ecliptic coordinates
have marginal $1\sigma$ uncertainties of
$\Delta\lambda \simeq 3.9 \times 10^{-3}\,\mathrm{rad}$ and
$\Delta(\sin\beta) \simeq 4.0 \times 10^{-3}$ around the true sky location.
Section~\ref{sec:validation} examines how residual
subtraction errors and multimodal extrinsic degeneracies behave across
independent sources and noise realizations.

\subsection{Instrumental-noise parameters}
\label{sec:joint-noise}

\begin{figure}[tb]
 \centering
 \includegraphics[width=\linewidth]{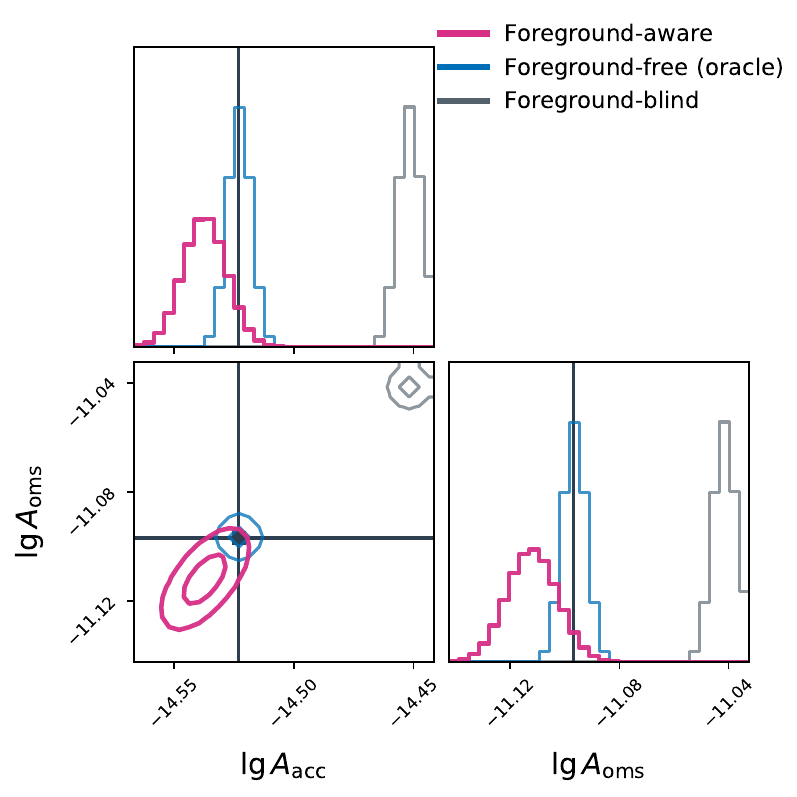}
 \caption{\label{fig:joint-noise-corner}Joint posterior of the
 instru\-mental-noise amplitudes $(\lg A_{\mathrm{acc}}, \lg A_{\mathrm{oms}})$,
 inferred together with the MBHB parameters of Fig.~\ref{fig:mbhb-corner} (same
 colors and truth markers). The foreground-blind posterior piles up at the upper
 prior boundary because of unmodeled Galactic power. The foreground-aware
 analysis recovers both design amplitudes within $1.9\sigma$;
 its uncertainties are larger than those of the foreground-free oracle because
 of the spline corrections.}
\end{figure}

Figure~\ref{fig:joint-noise-corner} shows the posteriors of the
instru\-mental-noise amplitudes $(\lg A_{\mathrm{acc}}, \lg A_{\mathrm{oms}})$
inferred together with the MBHB parameters. In the foreground-blind analysis,
the noise model absorbs the unmodeled Galactic power, and both amplitudes are
pushed to the upper boundaries of their priors (upper-right corner of
Fig.~\ref{fig:joint-noise-corner}). This pile-up indicates that the model is
misspecified. The foreground-free oracle recovers $A_{\mathrm{acc}}$ and
$A_{\mathrm{oms}}$ with fractional $1\sigma$ uncertainties of $0.12\%$ and
$0.11\%$, respectively. Their posterior medians differ from the design
amplitudes by $-0.04\%$ and $+0.10\%$.

With the foreground subtraction and the spline corrections included, the joint
analysis gives
\begin{align}
 \lg A_{\mathrm{acc}} &= -14.537^{+0.008}_{-0.007},\\
 \lg A_{\mathrm{oms}} &= -11.112 \pm 0.008,
\end{align}
both consistent with the design amplitudes within $1.9\sigma$. The noise posteriors are $\sim 15$ times wider than in the oracle
analysis (a $\sim 1.8\%$ amplitude uncertainty). This broadening comes from the
degeneracy between the overall noise amplitudes and the spline corrections,
which absorb smooth subtraction residuals at the percent level. The downward shifts of both medians are consistent with some instrumental
noise power being removed along with the foreground. All twelve spline-knot
medians lie within the prior range
($\max_{m,c}\vert{}\mathrm{median}(y_m^c)\vert{} \le 0.091 < 0.15$). This
diagnostic shows no saturation of the allowed spline amplitudes.

\subsection{Coupling between the waveform and the foreground estimate}
\label{subsec:template-absorption}

We assess the update schedule of Sec.~\ref{subsec:cached} by measuring the local
response of the foreground estimate to the MBHB template. We randomly select
$K=50$ source parameter vectors $\theta_k$ from the representative
foreground-aware chain before calibration and recompute
$\hat{g}_k=\mathcal{G}_{\mathrm{GB}}[d-h(\theta_k)]$ with the same windowing and
normalization as in the main analysis. Here $K$ is the number of diagnostic
samples, and $k$ labels a sample. The scatter of these estimates is small
compared with the instrumental noise. Dividing the scatter in each bin by the
noise standard deviation per quadrature, $\sqrt{S_c(f)/(4\Delta f)}$, gives RMS
ratios over the band of $0.0036$ in $A$ and $0.0037$ in $E$. Summed over
approximately $3\times10^5$ frequency bins per channel, with diagonal weights
$4\Delta f/S_c(f)$, the scatter has a noise-weighted norm of approximately
$2.9$. With the same weighting, the estimate computed at the marginal posterior
medians differs from the frozen foreground estimate by a norm of
approximately $2.4$. Small variations in each bin can therefore add up
to a non-negligible difference at the level of the whole waveform.

We quantify this coupling through the \mbox{template absorption} coefficient,
\begin{equation*}
 \beta_k =
 -\frac{(\delta\hat{g}_k \mid \delta h_k)_w}
       {(\delta h_k \mid \delta h_k)_w}.
\end{equation*}
Here $\delta h_k=h(\theta_k)-h(\theta_{\mathrm{med}})$ and
$\delta\hat{g}_k=\hat{g}_k-
\mathcal{G}_{\mathrm{GB}}[d-h(\theta_{\mathrm{med}})]$, where
$\theta_{\mathrm{med}}$ is the vector of marginal posterior medians.
The noise-weighted inner product is
\begin{equation*}
 (a\mid b)_w =
 4\Delta f\sum_{c\in\{A,E\}}\sum_{f\in\mathcal{B}}
 \frac{\operatorname{Re}[a_c^*(f)b_c(f)]}{S_c(f)},
\end{equation*}
where $\mathcal{B}$ is the network processing band and $S_c(f)$ is the
injected instrumental-noise PSD. This diagnostic uses diagonal channel
weights and omits the cross-spectrum. A positive $\beta_k$ indicates
that the change in the foreground estimate opposes the waveform change
along the direction $\delta h_k$. We summarize these coefficients by their
median, $\beta_{\mathrm{abs}}=\operatorname{median}_k\beta_k$.

Over the 50 draws, $\beta_{\mathrm{abs}}=0.76^{+0.04}_{-0.05}$, where the range
spans the central $68\%$ of the 50 coefficients. 
As a separate check, we projected $-\delta\hat{g}_k$ and $\delta h_k$ onto each of 
the eleven template-derivative directions and, for each direction, regressed the 
projected components of $-\delta\hat{g}_k$ on those of $\delta h_k$ through the 
origin. The resulting slopes range from $0.65$ to $0.84$. In the scalar linear
approximation $\delta\hat{g}\approx-\beta_{\mathrm{abs}}\delta h$, recomputing
the foreground estimate for each trial would attenuate the residual response
along $\delta h$ by a factor of about $1-\beta_{\mathrm{abs}}$. This local
diagnostic measures a change in the residual sensitivity. The resulting
posterior width also depends on the covariance and the shape of the likelihood.
Holding the foreground fixed after burn-in keeps it independent of each trial
in the final sampling stage.

Figure~\ref{fig:data-overview} provides a complementary spectral check of
foreground subtraction. For this illustrative injection, we use the known
MBHB waveform to form the network input. In panel (a), where the MBHB is
weak, the subtracted spectrum approaches the design noise. Panels (b) and
(c) show agreement with the foreground-free reference where the MBHB
dominates and where it is comparable to the noise, respectively. In the
high-frequency window of panel (d), the MBHB is negligible and subtraction
suppresses the Galactic-binary peaks, leaving a spectrum near the design
noise. We add the MBHB and background powers for display. The joint
likelihood is evaluated on the complex Fourier residual in Eq.~\eqref{eq:mbhbresid}. The following section tests the statistical
consequences of residual errors across independent injections.

\section{STATISTICAL VALIDATION ACROSS SOURCES AND NOISE REALIZATIONS}
\label{sec:validation}

The results of Sec.~\ref{sec:example} use one MBHB injection, one noise
realization, and priors centered on the injected parameters. To assess coverage,
we use 32 calibration injections and test the resulting interval corrections
on 16 independent confirmation injections. The 48 analyses share the reference
Galactic foreground and have independent noise realizations. The injected MBHB
parameters are withheld from the corresponding inference runs and used to
assess recovery and coverage. After applying the hybrid interval correction
defined in this section, empirical coverage for both noise amplitudes and all
five intrinsic parameters is within the pointwise $2\sigma$ binomial band
at $68\%$ credibility on the 16 confirmation sources. The $95\%$ chirp-mass
intervals show residual undercoverage. The
systematic errors that require this calibration are small in absolute terms, a
few parts in $10^5$ in chirp mass and $\sim 5 \times 10^{-4}$ in mass ratio.
They are resolved here only because the joint analysis reaches nearly the
precision of the oracle. For comparison, the foreground-blind analysis of
Fig.~\ref{fig:mbhb-corner} is offset by up to $12\sigma$, and its noise posteriors pile up at the prior boundary.

We introduce two calibration steps into the likelihood of
Sec.~\ref{subsec:likelihood} to constrain the instrumental-noise amplitudes
at a precision close to the per-mille level of the foreground-free analysis.

First, we
measure the residual power left by the network subtraction in separate simulations with known source and noise parameters. We evaluate 
the residual at the true waveform,
$r_c(f) = d_c(f) - h_c(f; \theta_{\mathrm{true}}) - \hat{g}_c(f)$, and average
its periodogram relative to the injected noise PSD in coarse logarithmic
frequency bands,
\begin{equation}
 \tau_c(f) = \left\langle \frac{2\Delta f\, |r_c(f)|^2}{S_c^{\mathrm{true}}(f)} \right\rangle_{\mathrm{band}}, \qquad c \in \{A, E\},
 \label{eq:tau}
\end{equation}
and interpolate the result smoothly across the network processing band. Here
$\tau_c=1$ means that the band average of the residual-to-design power ratio
equals unity. We then rescale the covariance of
Eq.~\eqref{eq:instrumental-covariance} as $S_{AA} \mapsto \tau_A S_{AA}$,
$S_{EE} \mapsto \tau_E S_{EE}$, and
$S_{AE} \mapsto \sqrt{\tau_A \tau_E}\, S_{AE}$. This rescaling centers the covariance on a calibrated estimate of the
residual spectrum. The splines describe smooth departures from that estimate.

Second, we project the spline basis orthogonally to the overall noise-scale
direction and the acceleration-to-readout power direction at the reference
amplitudes. This reduces the local degeneracy between the spline coefficients
$\eta$ and noise amplitudes $\theta_n$.
The coefficients multiply the projected basis functions, so their values
need not equal the spectral corrections at the original knot positions. The fractional $1\sigma$ uncertainties
in $A_{\mathrm{acc}}$ and $A_{\mathrm{oms}}$ are then approximately $0.1\%$,
comparable to the oracle. Their calibration can then be tested stringently
across noise realizations.

In a matched-realization diagnostic with seven independent noise draws of the
representative binary, we measure $\tau_c(f)$ separately on each realization
using its injected parameters.
The mean pulls are $-0.19$ for $\lg A_{\mathrm{acc}}$ and $+0.44$ for
$\lg A_{\mathrm{oms}}$. For an observation with unknown true
parameters, we instead fix $\tau_c(f)$ to the mean from calibration simulations. Applying one fixed $\tau_c(f)$ to all realizations leaves a
common offset of up to $+16\sigma_{\mathrm{oracle}}$ that tracks the
$\sim 0.3\%$ scatter of the residual-power ratio between realizations. The ratio
$\tau_c(f)$ therefore behaves like a calibration quantity of the data set,
similar to an instrumental transfer function. When a fixed mean is used for all
sources, the resulting scatter ($\sim 1\text{--}3\sigma_{\mathrm{oracle}}$, or
a relative systematic uncertainty of $\sim 0.23\%$ in each noise amplitude) must be included
in the total noise uncertainty.

Across the same seven noise realizations, the intrinsic MBHB parameters show
small systematic offsets associated with the fixed foreground estimate.
For $q$, $\chi_{1z}$, and $\chi_{2z}$, the pulls have magnitudes of
$0.4\text{--}6.7$ and retain the same sign across all seven realizations;
the offset in $q$ is approximately $5\times10^{-4}$.
These offsets persist when the frozen foreground estimate is replaced by
the average of 16 foreground predictions evaluated at the anchor states
from the last 15 adaptive updates and the freeze point.
In the tested realizations, the pulls can reverse sign under a
\emph{tangent-projected} update, in which each prediction $\hat{g}_u$
is projected orthogonal to the span of the waveform $h(\theta_u)$ and
its eleven parameter derivatives $\partial_j h(\theta_u)$.
This behavior is consistent with the template absorption
($\beta_{\mathrm{abs}}\simeq 0.76$) quantified in
Sec.~\ref{subsec:template-absorption}.

\begin{figure}[tb]
 \centering
 \includegraphics[width=\linewidth]{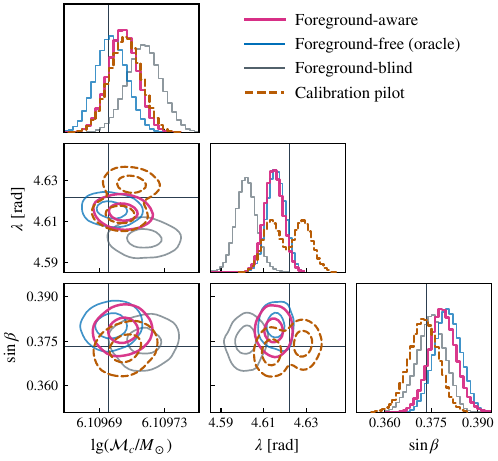}
 \caption{\label{fig:calibration-compact}Matched-realization calibration pilot for the
logarithmic detector-frame chirp mass $\lg(\mathcal M_c/M_\odot)$, ecliptic longitude $\lambda$,
and sine of the ecliptic latitude $\sin\beta$. The gold dashed curves
show the equal-weight mixture of the two calibrated chains. The
foreground-blind (gray), foreground-aware (magenta), and foreground-free
(blue) curves are the same posteriors as in Fig.~\ref{fig:mbhb-corner}.
Black lines mark injected values.}
\end{figure}

Figure~\ref{fig:calibration-compact} shows a matched-realization
calibration pilot for the binary in Table~\ref{tab:injection}. We estimate
$\tau_c(f)$ using the injected waveform and noise spectrum of this
realization. Both chains use the projected spline basis. We pool equal
numbers of samples from the standard and tangent-projected foreground
updates. For this injection, the mixture moves both sky-coordinate
medians closer to their injected values and retains a positive offset in
chirp mass. Appendix~\ref{app:calibration-pilot}
(Fig.~\ref{fig:calibration-full}) shows all eleven source parameters and
both noise amplitudes. The independent confirmation tests use a
fixed $\tau_c(f)$ from separate calibration simulations.

\begin{figure*}[tb]
 \centering
 \includegraphics[width=0.98\linewidth]{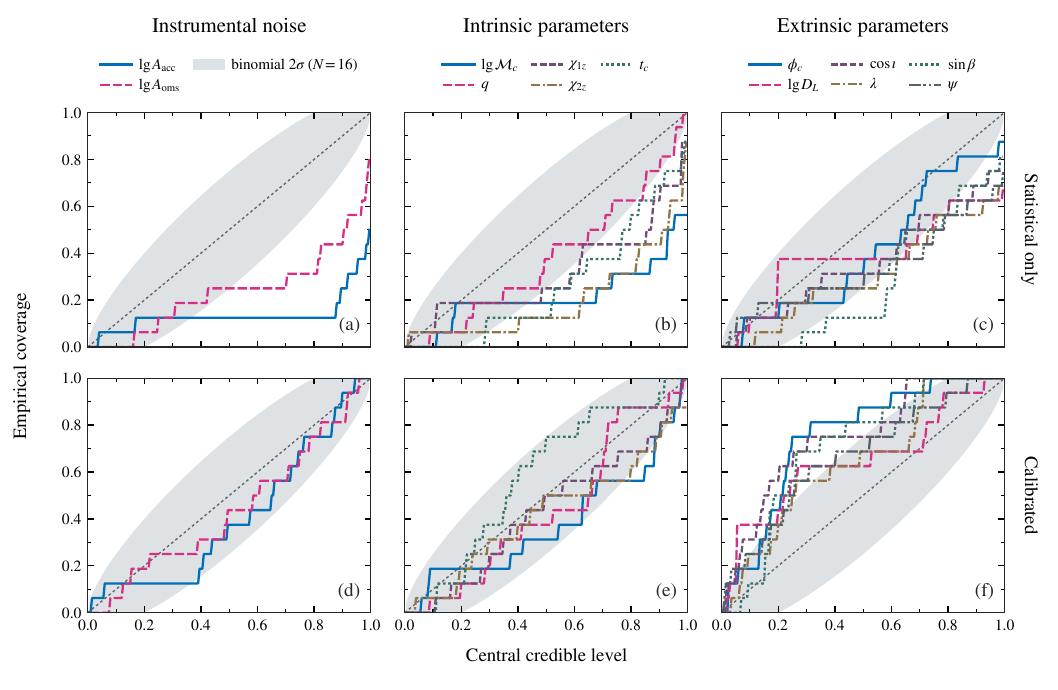}
 \caption{\label{fig:e4-pp}Empirical coverage of central credible intervals as a
 function of the nominal credible level, for the 16 confirmation sources. All
 panels use symmetric Gaussian intervals for the same 16 confirmation injections. Top
 row: statistical uncertainties $\sigma_{\mathrm{stat}}$ only. Bottom row: calibrated
 uncertainties. In the bottom row, $q$, $\chi_{1z}$, and $\chi_{2z}$ use the
 equal-weight mixture posterior at its statistical width, whereas
 $\lg \mathcal{M}_c$, $t_c$, the extrinsic parameters, and the noise amplitudes
 use the inflated uncertainty
 $\sigma_{\mathrm{tot}} = \sigma_{\mathrm{stat}}\sqrt{1 + \rho^2}$, with $\rho$ fitted
 only on the 32 calibration sources and then held fixed. Gray bands show the approximate pointwise $2\sigma$ binomial band
 for $N = 16$. With statistical
 uncertainties alone, the intervals under-cover because of the scatter of
 $\tau_c$ between realizations (a), the offset caused by the frozen foreground
 estimate (b), and secondary extrinsic modes (c). With calibration, the
 $68\%$ coverage for the noise (d) and intrinsic (e) parameters is within the
 gray bands. The intervals for $\lg \mathcal{M}_c$ still under-cover at
 $95\%$ credibility.}
\end{figure*}

We test two prescriptions for the systematic error associated with a fixed
foreground estimate:

\begin{enumerate}
\item \emph{Adding a systematic uncertainty in quadrature}: we combine the
statistical uncertainty $\sigma_{\mathrm{stat}}$ with a proportional systematic term
$\sigma_{\mathrm{sys}} = \rho\,\sigma_{\mathrm{stat}}$ to obtain
$\sigma_{\mathrm{tot}} = \sigma_{\mathrm{stat}}\sqrt{1 + \rho^2}$. We fit $\rho$ from the
mean squared pulls of the calibration ensemble; and

\item \emph{An equal-weight mixture of two posterior estimates}: for each
source, we pool samples from the standard and tangent-projected MCMC runs.
The standard and tangent-projected updates can produce offsets of opposite
sign, as seen in the noise-realization tests above. In the mixture, the mean pulls of $q$, $\chi_{1z}$, $\chi_{2z}$, 
and $t_c$ fall below $0.8$. Their variances are close to unity when normalized by the mixture widths,
and the median broadening is $1.7\text{--}1.8\times$. The residual offset in $\lg\mathcal{M}_c$ has the same
sign in both variants and therefore persists in the mixture. For the hybrid
prescription in Fig.~\ref{fig:e4-pp}, we use the mixture for
$(q, \chi_{1z}, \chi_{2z})$ and add systematic uncertainties in quadrature to
the standard-chain uncertainties for $\lg\mathcal{M}_c$ and $t_c$.
\end{enumerate}

Figure~\ref{fig:e4-pp} shows the prob\-a\-bil\-ity–\allowbreak prob\-a\-bil\-ity
(P-P) coverage test for these analyses. The 32 calibration and 16 confirmation
sources have matched-filter SNRs between $6 \times 10^3$ and $3.4 \times 10^4$,
evaluated for the template at the center of the prior box. Each source has its
own noise realization and different masses, spins, coalescence time, distance,
and sky position. Each injection is drawn uniformly from its prior box, with bounds based
on approximately $\pm 10\sigma$ from the pilot analysis and scaled
inversely with the SNR of the central template. The walkers are initialized uniformly over the whole prior
box. We initialize the foreground cache at the center of the prior box and
fix $\tau_c(f)$ to the mean estimated from the calibration simulations.

Panels (a)--(c) of Fig.~\ref{fig:e4-pp} show undercoverage when the intervals
include only statistical uncertainties. This behavior is consistent with the
variation of $\tau_c$ between noise realizations and with errors in the fixed
foreground estimate. The campaign resolves biases
at the level of a few parts in $10^5$. Fitting the ratios of systematic to
statistical uncertainty on the 32 calibration sources gives
$\rho = (1.8,\allowbreak 2.0,\allowbreak 2.5,\allowbreak 2.8,\allowbreak 2.4)$
for $(\lg \mathcal{M}_c, q, \chi_{1z}, \chi_{2z}, t_c)$ and $\rho = (2.8, 1.8)$
for $(\lg A_{\mathrm{acc}}, \lg A_{\mathrm{oms}})$. We hold these ratios fixed
when applying the hybrid prescription to the 16 confirmation sources
shown in panels (d)--(f) of Fig.~\ref{fig:e4-pp}. For both noise amplitudes and
all five intrinsic parameters, coverage at the $68\%$ level lies within the
pointwise $2\sigma$ binomial band. The $95\%$ intervals for $\lg \mathcal{M}_c$
contain 13 of the 16 injected values. The standard deviation of the pulls increases from $2.0$ in calibration to $2.6$ in confirmation. 
This suggests that the tails of the chirp-mass error distribution vary across sources.

Eight of the 32 calibration chains converge to a secondary mode in sky position
and orientation. Such degeneracies also occur in the foreground-free controls
with broad angular priors. Posterior concentration near an edge of the
prior box identifies these cases without using the injected values. None
of the confirmation chains is trapped in a secondary mode, so the calibrated
extrinsic uncertainty ratios ($\rho \simeq 3.3\text{--}4.8$) give conservative
intervals and mild over-coverage in Fig.~\ref{fig:e4-pp}(f). The spline
diagnostic of Sec.~\ref{subsec:likelihood} shows no concentration at the prior
boundaries: across the 32 calibration and 16 confirmation analyses, the spline
coefficient medians have magnitudes below $0.055$, within the allowed domain
$\vert{}y_m^c\vert{} \le 0.15$.


\section{GENERALIZATION ACROSS CNF-DERIVED POPULATIONS AND NOISE DRAWS}
\label{sec:generalization}

The tests of Sec.~\ref{sec:validation} vary the MBHB sources and noise
realizations but always use the foreground from the reference TDC II catalog.
We next vary the
foreground population through controlled perturbations of the fitted CNF model.
These tests assess the response of the fixed network and spectral calibration to
departures from the reference catalog.

We draw new realizations from the CNF of Sec.~\ref{sec:predictor} and perturb
their standardized six-dimensional feature vectors $u$ as
$u_{\mathrm{test}} = u + \Delta u + \mathcal{N}(0, \sigma_{\mathrm{jit}}^2 I)$.
In some conditions we also multiply the number of sources drawn per segment by a
constant factor. The conditions are:

\begin{enumerate}
\item \textsf{ID-CNF}, an independent baseline realization drawn directly from
the unperturbed flow;

\item \textsf{JIT-0.25}, which adds Gaussian perturbations with
$\sigma_{\mathrm{jit}} = 0.25$ to all standardized binary parameters;

\item \textsf{AMP+0.5} and \textsf{AMP-0.5}, which shift the standardized
$\log_{10}\mathcal{A}$ distribution by $\Delta u = \pm 0.5$, corresponding to a
median strain amplitude that is approximately $31.2\%$ higher or $23.8\%$
lower, respectively;

\item \textsf{FDOT+0.5}, which shifts the standardized frequency derivative
coordinate $200\log_{10}\dot{f}_0$ upward by $\Delta u = +0.5$; and

\item three changes in source density: \textsf{DENSEx1.5} ($1.5\times$ the total
source count), \textsf{SPARSEx0.5} ($0.5\times$ the total source count), and
\textsf{BRIGHTx1.5} ($1.5\times$ the count in the bright population stratum and
$0.5\times$ the count in the confusion stratum). The last case triples the ratio
of bright to confusion sources at roughly half the total count.
\end{enumerate}

For tests on individual segments, we combine these eight populations with three
noise configurations: diagonal noise at the nominal amplitudes
(\textsf{DIAG-NOMINAL}), nominal noise with the full Hermitian $A/E$ correlation
(\textsf{CORR-NOMINAL}), and diagonal noise with shifted amplitudes
$(1.25 A_{\mathrm{acc}}, 0.80 A_{\mathrm{oms}})$ (\textsf{DIAG-SCALE}). This
gives 24 combinations, each evaluated on 128 segments (four population seeds
$\times$ 32 segments). The seeds are separate from all training and validation
seeds, and the combinations are paired through common random numbers. For
\textsf{JIT-0.25}, perturbed values outside the physical range
$\cos\iota \in [-1, 1]$ ($5.85\%$ of draws) are clipped to the boundary.

\begin{figure*}[tb]
 \centering
 \includegraphics[width=0.92\linewidth]{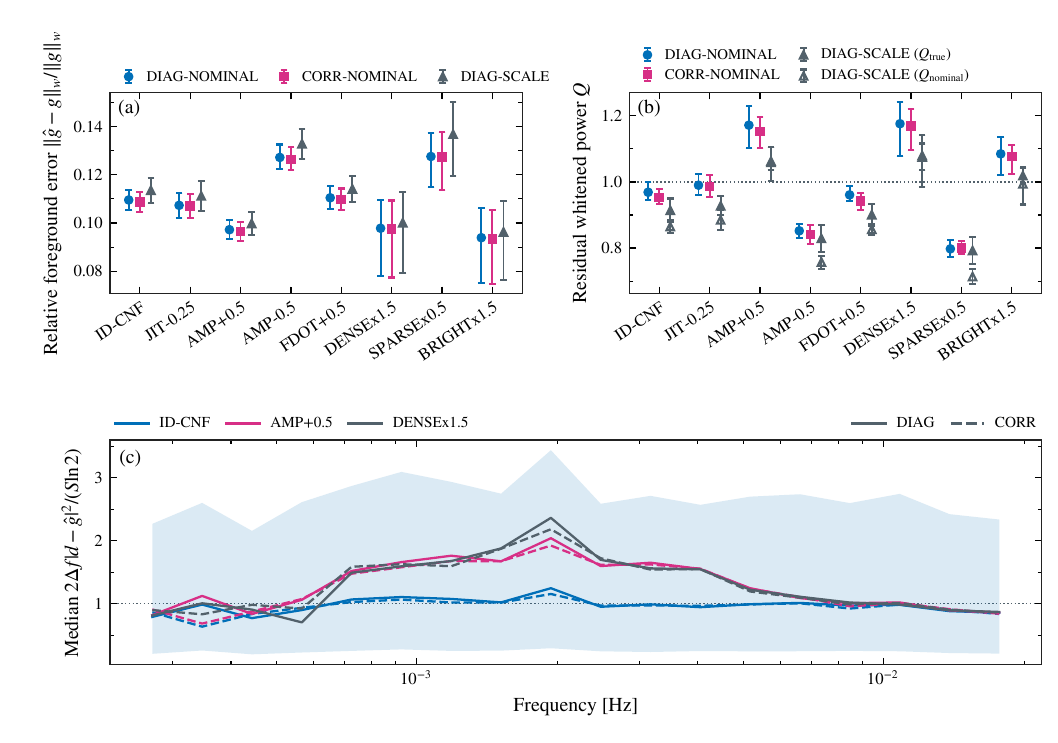}
 \caption{\label{fig:generalization-segments}Segment-level tests for eight
 CNF-derived populations and three noise configurations (24 combinations, 128
 segments each, from four independent population seeds). In (a) and (b), markers
 and error bars show the mean and $95\%$ bootstrap confidence interval over the
 four seeds. (a) Noise-weighted relative error of the foreground reconstruction,
 $\Vert{}\hat{g} - g\Vert{}_w / \Vert{}g\Vert{}_w$; the diagonal (blue circles)
 and full $A/E$ correlated (magenta squares) noise models agree at the
 sub-percent level. (b) Median whitened residual power $Q$, normalized to approach unity for
 Gaussian noise whitened by its true PSD. For \textsf{DIAG-SCALE}, filled and open triangles show $Q$
 computed with the true (shifted) PSD ($Q_{\mathrm{true}}$) and with the nominal
 PSD ($Q_{\mathrm{nominal}}$); all $Q_{\mathrm{true}}$ values lie inside the
 diagnostic range $[0.70, 1.40]$. (c) Median whitened residual power as a
 function of frequency for three populations, with diagonal (solid) and
 correlated (dashed) nominal noise. The shaded band shows the
 $16\text{th}\text{--}84\text{th}$ percentile range over bins for the
 \textsf{ID-CNF} baseline.}
\end{figure*}

Figure~\ref{fig:generalization-segments} summarizes the segment-level results.
In panel (a), the noise-weighted relative error of the foreground
reconstruction, $\Vert{}\hat{g} - g\Vert{}_w / \Vert{}g\Vert{}_w$, is $0.110$
($95\%$ bootstrap confidence interval $[0.105, 0.114]$) for the \textsf{ID-CNF}
baseline. Over all 24 combinations it ranges from $0.094$ (\textsf{BRIGHTx1.5})
to $0.137$ (\textsf{SPARSEx0.5} with \textsf{DIAG-SCALE}). The denser and brighter foreground variants generally have smaller
fractional errors. The pooled complex
coherence between $\hat{g}$ and $g$ lies between $0.92$ and $0.97$ in every
case. Results with diagonal and correlated noise agree within $1\%$
(relative-error ratio $0.993$ for the baseline), consistent with the small
coherence $\vert{}S_{AE}\vert{}/\sqrt{S_{AA}S_{EE}} \sim 4 \times 10^{-5}$ of
the unequal-arm noise model. In panel (b), the median whitened residual power
$Q = \mathrm{median}_{c,f}[2\Delta f \vert{}d_c - \hat{g}_c\vert{}^2 / S_c(f)] / \ln 2$,
normalized so that $Q \to 1$ for pure Gaussian noise, is $0.969$ for
\textsf{ID-CNF}. It stays within $[0.793, 1.176]$ for all combinations, well
inside the diagnostic range $[0.70, 1.40]$. For \textsf{DIAG-SCALE}, comparing
$Q$ computed with the true shifted PSD ($Q_{\mathrm{true}} = 0.914$) and with
the nominal PSD ($Q_{\mathrm{nominal}} = 0.865$) separates the quality of the
subtraction from the imposed mismatch in noise level.

\begin{figure*}[tb]
 \centering
 \includegraphics[width=0.9\linewidth]{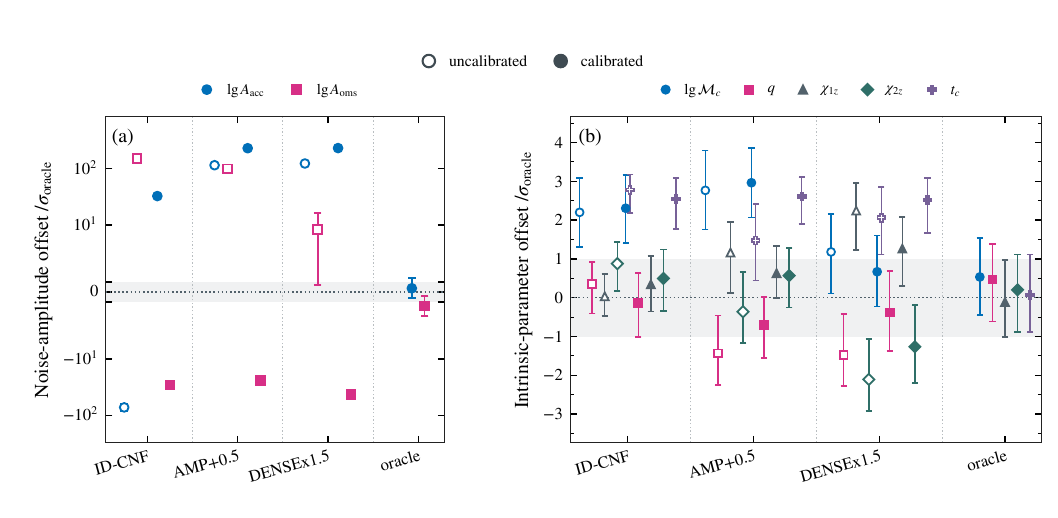}
 \caption{\label{fig:generalization-pe}Full-band parameter estimation with
 CNF-derived foreground populations, for one hidden MBHB injection from the
 validation set and correlated $A/E$ noise. Markers and error bars show
 posterior medians and central $68\%$ credible intervals relative to the
 injected values, in units of the uncertainty scale
 $\sigma_{\mathrm{oracle}}$ of the foreground-free oracle (gray band:
 $\pm 1\sigma_{\mathrm{oracle}}$). Open symbols: analyses without calibration
 (no $\tau_c$ rescaling, spline basis not projected). Filled symbols: calibrated
 analyses of the same data. The foreground-free oracle is shown on the right.
 (a) Instru\-mental-noise amplitudes
 $(\lg A_{\mathrm{acc}}, \lg A_{\mathrm{oms}})$ on a symmetric logarithmic
 scale; (b) the five intrinsic MBHB parameters.}
\end{figure*}

We next apply the fixed 25-dimensional pipeline with correlated $A/E$ noise to
data covering the full analysis band. Within the network processing band, we
replace the catalog foreground with tiled realizations of \textsf{ID-CNF},
\textsf{AMP+0.5}, and \textsf{DENSEx1.5}. We reuse one MBHB injection and its
prior box from the validation campaign, without supplying the injected
parameters to the inference procedure. For each population, we perform matched
analyses (9000 steps per chain): a \emph{calibrated} run using the fixed
catalog-derived mean $\tau_c(f)$ and the orthogonalized spline basis of
Sec.~\ref{sec:validation}, and an uncalibrated control omitting both
adjustments. The data, priors, network weights, and sampler settings are
otherwise identical. These runs apply the same catalog-derived $\tau_c(f)$ to all tested populations. The matched-realization pilot
(Fig.~\ref{fig:calibration-compact}) uses a correction estimated from its
own realization.

Figure~\ref{fig:generalization-pe} shows the posterior medians and
central $68\%$ credible intervals relative to the injection, in units of
the foreground-free uncertainty scale $\sigma_{\mathrm{oracle}}$
(corresponding to fractional uncertainties of $0.12\%$ and $0.11\%$ in
$A_{\mathrm{acc}}$ and $A_{\mathrm{oms}}$, respectively). The intrinsic parameters in Fig.~\ref{fig:generalization-pe}(b)
change little under these population perturbations or the choice of spectral
calibration. Across all six analyses with foreground subtraction, every
intrinsic median lies within $3\sigma_{\mathrm{oracle}}$ of the injection, and
no chain is trapped in a secondary extrinsic mode. Adding the spectral
calibration shifts any MBHB median by at most $1.13\sigma_{\mathrm{oracle}}$.

The noise amplitudes in Fig.~\ref{fig:generalization-pe}(a) are more sensitive
to changes in the foreground population. For the unperturbed \textsf{ID-CNF}
population, calibration reduces the absolute offsets in
$(\lg A_{\mathrm{acc}}, \lg A_{\mathrm{oms}})$ from
$(72.8, 152.9)\sigma_{\mathrm{oracle}}$ without calibration, corresponding to
$-6.7\sigma$ and $+14.7\sigma$ using that chain's wider credible intervals, to
$(32.5, 29.4)\sigma_{\mathrm{oracle}}$. For the perturbed \textsf{AMP+0.5} and
\textsf{DENSEx1.5} populations, the fixed catalog-derived $\tau_c(f)$
overcorrects $\lg A_{\mathrm{acc}}$: its offset increases from
$\sim 115\text{--}123\sigma_{\mathrm{oracle}}$ to
$\sim 231\sigma_{\mathrm{oracle}}$. Five of the six chains have spline coefficient
medians satisfying $\max \vert{}\mathrm{median}(y_m^c)\vert{} \ge 0.14$, with
values of $0.146\text{--}0.150$ near the hard bound $0.15$; the corresponding
value for the foreground-free reference is $0.016$. For this MBHB injection, the intrinsic medians are comparatively stable
across the tested populations. The noise biases and the concentration of
spline posteriors near their boundaries indicate limited transfer of the
catalog-derived calibration.


\section{DISCUSSION AND OUTLOOK}
\label{sec:discussion}

We have tested joint Bayesian inference of MBHB and instrumental-noise
parameters using a learned complex foreground estimate and a physical
likelihood with spline corrections for smooth spectral discrepancies. For the
representative binary, the foreground-aware analysis substantially reduces
the mass-ratio and spin offsets, gives source posteriors close to the
foreground-free reference, and recovers both noise amplitudes within
$1.9\sigma$. Empirical interval corrections improve coverage in the independent
confirmation set, with residual undercoverage for the chirp mass at high
credibility. The population-perturbation tests show that the residual-power
calibration depends on the foreground population.

The network estimates the complex foreground realization entering the
waveform likelihood. This use complements learned source-level posteriors
\cite{Delmond2026NPE,Houba2026SlotFlowGB,SartorMentasti2026Flow}, population
inference from strain or spectral summaries
\cite{Srinivasan2025Bypass,DeSanti2026Foreground}, and population-informed
models for global fits \cite{Criswell2026PELARGIR}.

The periodic foreground updates resemble the separation into source and noise
blocks used in global-fit methods
\cite{LittenbergCornish2023,Katz2024Erebor,Deng2025GeeMoo}. Crowder and Cornish
exploited frequency locality by updating blocks of overlapping Galactic binaries
within a fit to the full LISA band \cite{CrowderCornish2007BAM}. Here, the overlap-discard procedure combines
predictions from short spectral windows into a full-band foreground estimate,
which is updated during the adaptive stage (Sec.~\ref{subsec:cached}) and then
held fixed.
The foreground realization is not sampled, so the final posterior is
conditional on this point estimate. A possible extension to a hybrid global fit
would use a learned model of the unresolved confusion foreground while fitting
bright Galactic binaries explicitly. This combination has not been tested here.

The validation results show that residual spectral errors and coherent waveform
errors require separate treatment. The spline model in Eq.~\eqref{eq:effective-covariance} accounts for smooth
spectral discrepancies
and broadens the noise-amplitude posteriors
(Fig.~\ref{fig:joint-noise-corner}). These posteriors remain conditional on the
fixed foreground estimate. The matched-realization pilot
(Fig.~\ref{fig:calibration-full}) shows the precision obtained after
residual-power calibration and spline orthogonalization when the injected
parameters are known. In
Sec.~\ref{sec:validation}, empirical
uncertainty corrections improve coverage for the noise and intrinsic source
parameters in the independent confirmation sample, although the chirp-mass
intervals still under-cover at high credibility. Broader posteriors alone
therefore do not establish correct calibration. The tests with perturbed
Galactic populations expose a further limitation: MBHB parameter recovery
remains comparatively stable, whereas the fixed spectral calibration leaves
substantial noise biases and can increase them in some cases. Calibration under
the reference foreground thus does not ensure reliable noise inference for a
different population. In the tested foreground-blind analyses and analyses with
perturbed populations, concentration near noise or spline prior boundaries
indicates model mismatch; remaining within those boundaries is not sufficient
to establish model validity.

Foreground subtraction must also preserve the phase and amplitude of the MBHB
signal. The network acts on the real and imaginary parts
$[\Re\bar{v}_A,\allowbreak \Im\bar{v}_A,\allowbreak \Re\bar{v}_E,\allowbreak \Im\bar{v}_E]$,
which makes the subtraction sensitive to phase, although this alone does not
rule out coherent subtraction errors. Its input is the residual
$d-h(\theta_u)$, which contains little MBHB signal when the template is close
to the true signal. The close agreement with the foreground-free oracle in
Sec.~\ref{sec:mbhb-recovery} shows that the net effect on the source-parameter
posteriors is small for this representative injection.

The diagnostic in Sec.~\ref{subsec:template-absorption} shows that changes in
the foreground prediction can partially compensate for local changes in the
MBHB waveform. This coupling motivates holding the foreground estimate fixed
during the final sampling stage. Freezing removes its dependence on the trial
template, but residual coherent errors remain and are assessed by the
calibration tests in Sec.~\ref{sec:validation}.

The analysis has the following limitations:
\begin{enumerate}
\item \emph{Localized inference}: The priors and initial walker distributions
cover local regions around high-SNR injections. The tests assess foreground
biases and uncertainty calibration, not blind searches or source detection.
\item \emph{Idealized detector noise}: The instrumental noise is stationary and
Gaussian, with a known analytic PSD described by two parameters. The simulations
do not include noise drifts, glitches, or data gaps.
\item \emph{Population model}: The tests in Sec.~\ref{sec:generalization} use
controlled perturbations within the fitted CNF family and expose limits to
transferring a fixed calibration of residual power. Tests with independently
generated astrophysical models of the Galactic binary population remain
necessary.
\end{enumerate}

The sensitivity to population changes motivates a learned calibration
model for the residual spectrum. Simulations spanning Galactic populations,
merger parameters, and detector conditions could train a model to predict a
distribution for the frequency-dependent correction $\tau_c(f)$ from
the $A/E$ spectra in reserved data intervals and from detector-state
measurements. Treating the correction as a latent function in the likelihood
would propagate its uncertainty into the instrumental-noise and source
posteriors. The waveform-coupling diagnostic
also motivates modeling the component of coherent subtraction error along
the MBHB waveform derivatives. Its uncertainty can affect source inference
even when the residual power agrees with the instrumental spectrum. Both
corrections would need tests on independent Galactic populations and noise
realizations to assess coverage and quantify any attenuation of injected
waveforms.

Time-frequency inputs could capture the annual modulation of the
anisotropic foreground and help distinguish it from changes in detector
noise. A probabilistic model of the unresolved component could then serve
as one component of a transdimensional Taiji global fit, with bright
Galactic binaries represented by individual waveform templates.



\begin{acknowledgments}

This work is supported by the National Key Research and Development Program of
China under Grant No. 2021YFC2203004, and by the National Natural Science
Foundation of China (NSFC) under Grants No. 12547104 and No. 12405076. We thank
the Taiji Scientific Collaboration for providing the Taiji Data Challenge II
simulation environment and the \texttt{Triangle} toolkit.
We thank Stanislav Babak for drawing our attention to the early work of
Crowder and Cornish on Galactic foreground subtraction for LISA
\cite{CrowderCornish2007BAM}.


\end{acknowledgments}

\section*{DATA AVAILABILITY}

All data used in this study are based on the Taiji Data Challenge II (TDC II)
dataset \cite{Du2026TDCII}. The project repository is available at
\url{https://github.com/zhang-dingkai/taiji-foreground-subtraction}.
The accompanying source bundle includes scripts and plotting inputs for
the foreground-subtraction spectrum (Fig.~\ref{fig:data-overview})
and the calibration pilot (Figs.~\ref{fig:calibration-compact}
and~\ref{fig:calibration-full}). It also includes inputs for the coverage
and population-perturbation figures.

\appendix

\section{Joint-inference configuration}
\label{app:sampling}

Table~\ref{tab:joint-settings} gives the model and sampling settings for the
25-dimensional analysis with foreground subtraction. The emcee stretch
move uses the scale parameter $a=2$, which controls the range of proposed
stretch factors, and an ensemble of $N_{\mathrm{walk}}=512$ walkers. For the
representative binary in Sec.~\ref{sec:example}, the preliminary adaptive run
initializes walkers within $\pm 0.006$ times each parameter's prior span around
its injected value. Matching the archived states identifies the restart
ensemble as the state saved at step 1700 of the adaptive run. The restarted
chain runs for 11500 steps with the foreground estimate fixed at the prediction
obtained from a walker state in that ensemble. We retain its final 1500 steps. The foreground-blind and foreground-free controls for the representative
injection omit the spline parameters (13 dimensions, 128 walkers). In the
48-source validation campaign (Sec.~\ref{sec:validation}) and tests with perturbed populations (Sec.~\ref{sec:generalization}), each chain evolves 512 walkers
for 9000 steps, with foreground updates every 15 steps through step 4000 and the
final 1500 steps retained with the estimate fixed.

\begin{table}[htbp]
 \caption{\label{tab:joint-settings}%
 Settings of the foreground-aware analysis of the representative binary. The
 validation tests and the tests with perturbed populations use the
 initialization and calibration procedures described in the main text.}
 \begin{ruledtabular}
 \begin{tabular}{ll}
 Quantity & Setting\\
 \colrule
 Likelihood band & $[10^{-5},10^{-2}]\,\mathrm{Hz}$\\
 Network processing band & $[10^{-4},10^{-2}]\,\mathrm{Hz}$\\
 Waveform / response & \textsc{BBHx} / unequal-arm TDI-2.0\\
 Spectral matrix & Full complex $A/E$\\
 Spline knots & 6 per channel\\
 Spline hard bound & $|y_m^c|\leq0.15$\\
 Spline prior scales & $\sigma_y=\sigma_\Delta=0.05$\\
 Number of parameters & $11+2+12=25$\\
 Sampler & \texttt{emcee} stretch move, $a=2$\\
 Walkers & 512\\
 Restart ensemble & Adaptive step 1700\\
 Adaptive refresh interval & 15 steps\\
 Fixed-foreground restart & 11500 steps\\
 Retained tail & 1500 steps\\
 Priors & Sec.~\ref{sec:jointmethod}\\
 \end{tabular}
 \end{ruledtabular}
\end{table}


\section{Posterior summaries and parameter recovery}
\label{app:posterior-summaries}

For parameter $j$ in realization $i$, we report the posterior
median $m_{ij}$ and the equal-tailed $68\%$ credible interval
$[\theta_{16,ij},\theta_{84,ij}]$. We define the uncertainty scale
$\sigma_{ij}$ and the pull relative to the injected value
$\theta_{j,\mathrm{true}}$ as
\begin{equation}
 \begin{aligned}
 \sigma_{ij} &= \frac{\theta_{84,ij}-\theta_{16,ij}}{2},\\
 p_{ij} &= \frac{m_{ij}-\theta_{j,\mathrm{true}}}{\sigma_{ij}}.
 \end{aligned}
 \label{eq:pull}
\end{equation}
Thus $\sigma_{ij}$ is half the width of the central $68\%$ posterior credible
interval; it approximates the standard deviation for a Gaussian posterior.
In the main text, $\sigma$ and $\sigma_{\mathrm{stat}}$ denote this scale for
the relevant parameter and analysis, and $\sigma_{\mathrm{oracle}}$ denotes
the corresponding scale of the foreground-free analysis. For the equal-weight
mixture, we calculate the median and percentiles from the pooled samples.
Table~\ref{tab:mbhb-recovery} gives the complete parameter recovery results.

\begin{table*}[tb]
 \caption{\label{tab:mbhb-recovery}Parameter recovery for the representative
 MBHB injection of Table~\ref{tab:injection}. The second column gives the
 posterior medians and equal-tailed $16\text{th}\text{--}84\text{th}$ percentile
 intervals from the 25-dimensional foreground-aware analysis. The last three
 columns give the pulls $p_{ij}$ defined in Eq.~\eqref{eq:pull} for the foreground-blind,
 foreground-aware, and foreground-free analyses, each relative to its own
 marginal uncertainty $\sigma_{ij}$. Angles are in radians, and the coalescence-time
 offset is in seconds.}
 \begin{ruledtabular}
 \renewcommand{\arraystretch}{1.15}
 \begin{tabular}{lcD{.}{.}{-1}D{.}{.}{-1}D{.}{.}{-1}}
 Coordinate & Foreground-aware median and interval &
 \multicolumn{1}{c}{$p_{\rm blind}$} & \multicolumn{1}{c}{$p_{\rm aware}$} & \multicolumn{1}{c}{$p_{\rm free}$}\\
 \colrule
 $\lg(\mathcal M_c/M_\odot)$ & $6.10970435^{+0.00000835}_{-0.00000825}$ & +2.18 & +1.07 & +0.21\\
 $q$ & $0.310218^{+0.000146}_{-0.000143}$ & -11.15 & +1.51 & +1.01\\
 $\chi_{1z}$ & $0.683743^{+0.000581}_{-0.000592}$ & +11.76 & -0.90 & -0.81\\
 $\chi_{2z}$ & $-0.21497^{+0.00247}_{-0.00239}$ & -11.92 & +1.04 & +0.90\\
 $(t_c-146.327\,\mathrm{d})/\mathrm{s}$ & $-0.0356^{+0.0665}_{-0.0668}$ & +7.21 & -0.53 & -0.14\\
 $\phi_c$ & $3.7824^{+0.0151}_{-0.0149}$ & +3.52 & +2.28 & +2.33\\
 $\lg(D_L/\mathrm{Mpc})$ & $3.73520^{+0.00250}_{-0.00231}$ & -2.20 & +0.21 & +0.53\\
 $\cos\iota$ & $0.64361^{+0.00927}_{-0.00877}$ & -2.06 & +0.16 & +0.60\\
 $\lambda$ & $4.61469^{+0.00403}_{-0.00386}$ & -4.59 & -1.82 & -1.52\\
 $\sin\beta$ & $0.37858^{+0.00412}_{-0.00397}$ & +0.38 & +1.30 & +1.69\\
 $\psi$ & $2.2312^{+0.0175}_{-0.0171}$ & +3.85 & +2.13 & +2.26\\
 \end{tabular}
 \end{ruledtabular}
\end{table*}

\section{Matched-realization calibration pilot}
\label{app:calibration-pilot}

\begin{figure*}[tb]
 \centering
 \includegraphics[width=\linewidth,height=0.81\textheight,keepaspectratio]{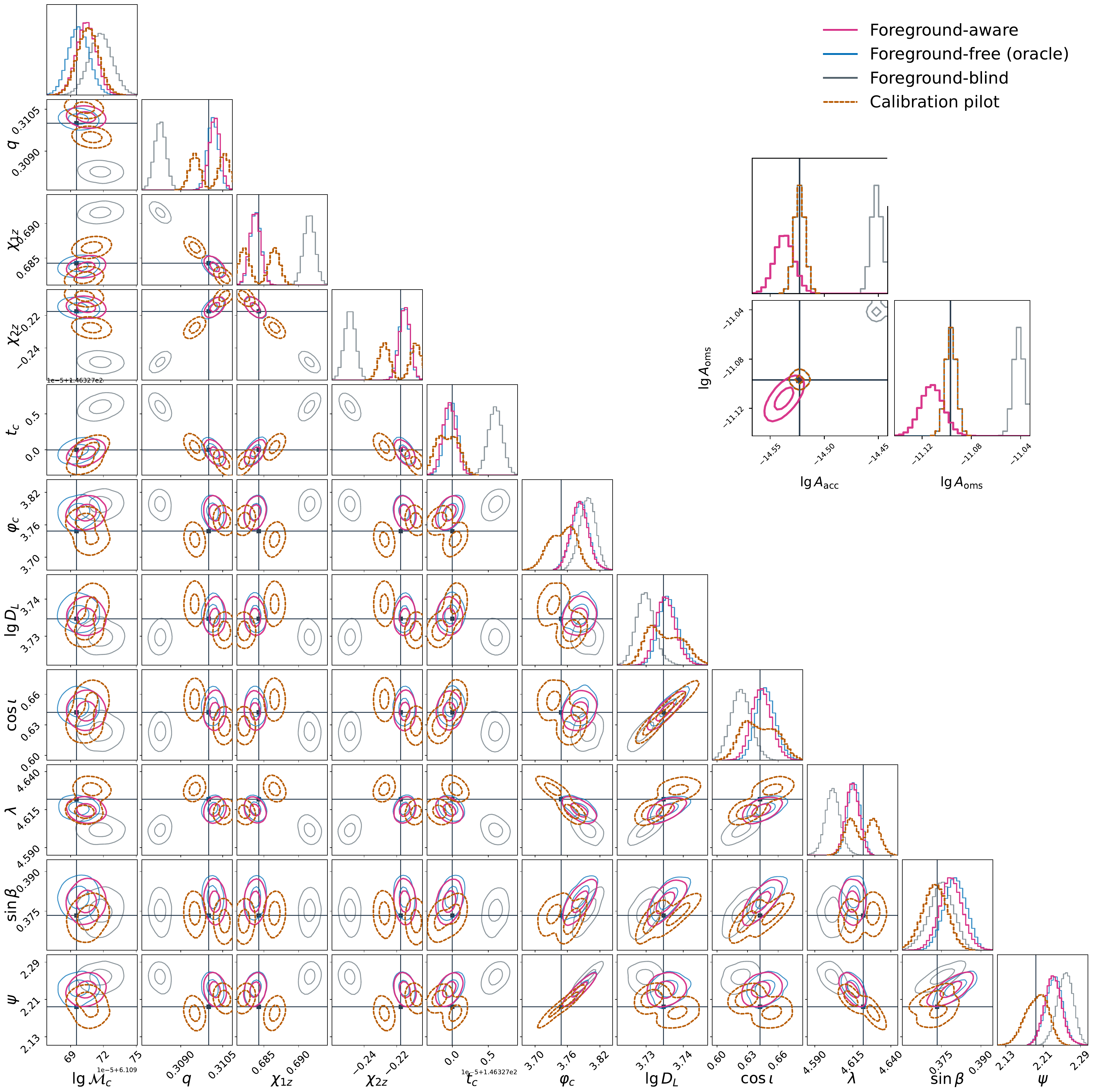}
 \caption{\label{fig:calibration-full}Four-way posterior comparison for the matched-realization
calibration pilot of Fig.~\ref{fig:calibration-compact}. The main corner
shows the eleven MBHB parameters. The upper-right corner shows
$(\lg A_{\mathrm{acc}},\lg A_{\mathrm{oms}})$ from the same chains.
Gold dashed curves show the equal-weight mixture of the standard and
tangent-projected calibrated runs. The foreground-blind (gray),
foreground-aware (magenta), and foreground-free (blue) posteriors are
those of Figs.~\ref{fig:mbhb-corner} and~\ref{fig:joint-noise-corner}.
Black lines mark injected values.}
\end{figure*}

Figure~\ref{fig:calibration-full} extends the comparison in
Sec.~\ref{sec:validation} to all sampled source and noise parameters of
physical interest. For the mass ratio and aligned spins, the standard and
tangent-projected chains give offsets of opposite sign. In their
equal-weight mixture, the medians of these three parameters lie within
$0.06$ times their respective central $68\%$ interval half-widths of the
injected values.

In the matched-realization pilot, the median values of
$\lg A_{\mathrm{acc}}$ and $\lg A_{\mathrm{oms}}$ differ from their injected
values by $-0.13$ and $+0.51$ times their respective central $68\%$ interval
half-widths. These intervals correspond to fractional amplitude uncertainties
of $0.12\%$ and $0.11\%$, respectively.

\clearpage
\bibliography{prd_mbhb_inference_v3_1125}

@misc{LISA2017,
  author        = {{Amaro-Seoane}, Pau and others},
  collaboration = {LISA},
  title         = {{Laser Interferometer Space Antenna}},
  eprint        = {1702.00786},
  archivePrefix = {arXiv},
  primaryClass  = {astro-ph.IM},
  year          = {2017}
}

@misc{Colpi2024LISA,
  author        = {{Colpi}, Monica and others},
  collaboration = {LISA},
  title         = {{LISA Definition Study Report}},
  eprint        = {2402.07571},
  archivePrefix = {arXiv},
  primaryClass  = {astro-ph.CO},
  year          = {2024}
}

@article{HuWu2017Taiji,
  author  = {Hu, Wen-Rui and Wu, Yue-Liang},
  title   = {{The Taiji Program in Space for gravitational wave physics and the nature of gravity}},
  journal = {Natl. Sci. Rev.},
  volume  = {4},
  number  = {5},
  pages   = {685--686},
  year    = {2017},
  doi     = {10.1093/nsr/nwx116}
}

@article{Ruan2020Taiji,
  author  = {Ruan, Wen-Hong and Guo, Zong-Kuan and Cai, Rong-Gen and Zhang, Yuan-Zhong},
  title   = {{Taiji program: Gravitational-wave sources}},
  journal = {Int. J. Mod. Phys. A},
  volume  = {35},
  number  = {17},
  pages   = {2050075},
  year    = {2020},
  doi     = {10.1142/S0217751X2050075X},
  eprint        = {1807.09495},
  archivePrefix = {arXiv},
  primaryClass  = {gr-qc}
}

@article{Luo2016TianQin,
  author  = {Luo, Jun and others},
  title   = {{TianQin: a space-borne gravitational wave detector}},
  journal = {Class. Quantum Grav.},
  volume  = {33},
  number  = {3},
  pages   = {035010},
  year    = {2016},
  doi     = {10.1088/0264-9381/33/3/035010},
  eprint        = {1512.02076},
  archivePrefix = {arXiv},
  primaryClass  = {astro-ph.IM}
}

@article{Ren2023TDC,
  author  = {Ren, Zhixiang and Zhao, Tianyu and Cao, Zhoujian and Guo, Zong-Kuan and Han, Wen-Biao and Jin, Hong-Bo and Wu, Yue-Liang},
  title   = {{Taiji data challenge for exploring gravitational wave universe}},
  journal = {Front. Phys.},
  volume  = {18},
  number  = {6},
  pages   = {64302},
  year    = {2023},
  doi     = {10.1007/s11467-023-1318-y},
  eprint        = {2301.02967},
  archivePrefix = {arXiv},
  primaryClass  = {gr-qc}
}

@article{Du2026TDCII,
  author        = {Du, Minghui and Wang, Pengcheng and Luo, Ziren and Han, Wen-Biao and others},
  title         = {{Towards Realistic Detection Pipelines of Taiji: New Challenges in Data Analysis and High-Fidelity Simulations of Space-Based Gravitational Wave Antenna}},
  journal       = {Sci. China Phys. Mech. Astron.},
  volume        = {69},
  number        = {4},
  pages         = {249501},
  year          = {2026},
  doi           = {10.1007/s11433-025-2870-8},
  eprint        = {2505.16500},
  archivePrefix = {arXiv},
  primaryClass  = {gr-qc}
}

@misc{TriangleCode,
  author       = {{Taiji Data Center}},
  title        = {{Triangle-Simulator: high-fidelity simulation toolkit for space-borne gravitational-wave detection}},
  year         = {2025},
  howpublished = {\url{https://github.com/TriangleDataCenter/Triangle-Simulator}}
}

@article{Nelemans2001,
  author  = {Nelemans, G. and Yungelson, L. R. and Portegies Zwart, S. F.},
  title   = {{The gravitational wave signal from the Galactic disk population of binaries containing two compact objects}},
  journal = {Astron. Astrophys.},
  volume  = {375},
  pages   = {890--898},
  year    = {2001},
  doi     = {10.1051/0004-6361:20010683}
}

@article{Korol2017,
  author  = {Korol, Valeriya and Rossi, Elena M. and Groot, Paul J. and Nelemans, Gijs and Toonen, Silvia and Brown, Anthony G. A.},
  title   = {{Prospects for detection of detached double white dwarf binaries with Gaia, LSST and LISA}},
  journal = {Mon. Not. R. Astron. Soc.},
  volume  = {470},
  number  = {2},
  pages   = {1894--1910},
  year    = {2017},
  doi     = {10.1093/mnras/stx1285}
}

@article{CornishRobson2017,
  author  = {Cornish, Neil and Robson, Travis},
  title   = {{Galactic binary science with the new LISA design}},
  journal = {J. Phys. Conf. Ser.},
  volume  = {840},
  pages   = {012024},
  year    = {2017},
  doi     = {10.1088/1742-6596/840/1/012024},
  eprint        = {1703.09858},
  archivePrefix = {arXiv},
  primaryClass  = {astro-ph.IM}
}

@article{RobsonCornishLiu2019,
  author  = {Robson, Travis and Cornish, Neil J. and Liu, Chang},
  title   = {{The construction and use of LISA sensitivity curves}},
  journal = {Class. Quantum Grav.},
  volume  = {36},
  number  = {10},
  pages   = {105011},
  year    = {2019},
  doi     = {10.1088/1361-6382/ab1101},
  eprint        = {1803.01944},
  archivePrefix = {arXiv},
  primaryClass  = {astro-ph.HE}
}

@article{Timpano2006,
  author  = {Timpano, Seth E. and Rubbo, Louis J. and Cornish, Neil J.},
  title   = {{Characterizing the galactic gravitational wave background with LISA}},
  journal = {Phys. Rev. D},
  volume  = {73},
  pages   = {122001},
  year    = {2006},
  doi     = {10.1103/PhysRevD.73.122001}
}

@article{Karnesis2021,
  author  = {Karnesis, Nikolaos and Babak, Stanislav and Pieroni, Mauro and Cornish, Neil and Littenberg, Tyson},
  title   = {{Characterization of the stochastic signal originating from compact binary populations as measured by LISA}},
  journal = {Phys. Rev. D},
  volume  = {104},
  number  = {4},
  pages   = {043019},
  year    = {2021},
  doi     = {10.1103/PhysRevD.104.043019},
  eprint        = {2103.14598},
  archivePrefix = {arXiv},
  primaryClass  = {astro-ph.IM}
}

@article{CornishCrowder2005,
  author  = {Cornish, Neil J. and Crowder, Jeff},
  title   = {{LISA data analysis using Markov chain Monte Carlo methods}},
  journal = {Phys. Rev. D},
  volume  = {72},
  pages   = {043005},
  year    = {2005},
  doi     = {10.1103/PhysRevD.72.043005}
}

@article{CrowderCornish2007BAM,
  author        = {Crowder, Jeff and Cornish, Neil J.},
  title         = {{Solution to the galactic foreground problem for LISA}},
  journal       = {Phys. Rev. D},
  volume        = {75},
  pages         = {043008},
  year          = {2007},
  doi           = {10.1103/PhysRevD.75.043008},
  eprint        = {astro-ph/0611546},
  archivePrefix = {arXiv},
  primaryClass  = {astro-ph}
}

@article{Littenberg2020GBMCMC,
  author  = {Littenberg, Tyson B. and Cornish, Neil J. and Lackeos, Kristen and Robson, Travis},
  title   = {{Global analysis of the gravitational wave signal from Galactic binaries}},
  journal = {Phys. Rev. D},
  volume  = {101},
  number  = {12},
  pages   = {123021},
  year    = {2020},
  doi     = {10.1103/PhysRevD.101.123021},
  eprint        = {2004.08464},
  archivePrefix = {arXiv},
  primaryClass  = {gr-qc}
}

@article{LittenbergCornish2023,
  author  = {Littenberg, Tyson B. and Cornish, Neil J.},
  title   = {{Prototype global analysis of LISA data with multiple source types}},
  journal = {Phys. Rev. D},
  volume  = {107},
  number  = {6},
  pages   = {063004},
  year    = {2023},
  doi     = {10.1103/PhysRevD.107.063004},
  eprint        = {2301.03673},
  archivePrefix = {arXiv},
  primaryClass  = {gr-qc}
}

@article{Katz2024Erebor,
  author        = {Katz, Michael L. and Karnesis, Nikolaos and Korsakova, Natalia and Gair, Jonathan R. and Stergioulas, Nikolaos},
  title         = {{Efficient GPU-accelerated multisource global fit pipeline for LISA data analysis}},
  journal       = {Phys. Rev. D},
  volume        = {111},
  number        = {2},
  pages         = {024060},
  year          = {2025},
  doi           = {10.1103/PhysRevD.111.024060},
  eprint        = {2405.04690},
  archivePrefix = {arXiv},
  primaryClass  = {gr-qc}
}

@article{Strub2024,
  author  = {Strub, Stefan H. and Ferraioli, Luigi and Schmelzbach, Cedric and St{\"a}hler, Simon C. and Giardini, Domenico},
  title   = {{Global analysis of LISA data with Galactic binaries and massive black hole binaries}},
  journal = {Phys. Rev. D},
  volume  = {110},
  number  = {2},
  pages   = {024005},
  year    = {2024},
  doi     = {10.1103/PhysRevD.110.024005},
  eprint        = {2403.15318},
  archivePrefix = {arXiv},
  primaryClass  = {gr-qc}
}

@misc{Delmond2026NPE,
  author        = {Delmond, Tanguy and Korsakova, Natalia and Oberlin, Thomas and Marsat, Sylvain and Basset, Antoine and Dobigeon, Nicolas},
  title         = {{Neural posterior estimation of Galactic Binary signals for the LISA mission}},
  eprint        = {2606.29039},
  archivePrefix = {arXiv},
  primaryClass  = {astro-ph.IM},
  year          = {2026}
}

@article{Srinivasan2025Bypass,
  author        = {Srinivasan, Rahul and Barausse, Enrico and Korsakova, Natalia and Trotta, Roberto},
  title         = {{Simulation-based population inference of LISA's Galactic binaries: Bypassing the global fit}},
  journal       = {Phys. Rev. D},
  volume        = {112},
  number        = {10},
  pages         = {103043},
  year          = {2025},
  doi           = {10.1103/shym-w46f},
  eprint        = {2506.22543},
  archivePrefix = {arXiv},
  primaryClass  = {astro-ph.GA}
}

@article{DeSanti2026Foreground,
  author        = {De Santi, Federico and Santini, Alessandro and Toubiana, Alexandre and Karnesis, Nikolaos and Gerosa, Davide},
  title         = {{Inferring the population properties of Galactic binaries from LISA's stochastic foreground}},
  journal       = {Phys. Rev. D},
  volume        = {113},
  number        = {12},
  pages         = {123006},
  year          = {2026},
  doi           = {10.1103/9lc5-vgw5},
  eprint        = {2602.18560},
  archivePrefix = {arXiv},
  primaryClass  = {astro-ph.HE}
}

@misc{Criswell2026PELARGIR,
  author        = {Criswell, Alexander W. and Banagiri, Sharan and Delfavero, Vera and Bustamante-Rosell, Maria Jose and Taylor, Stephen R. and Rosati, Robert},
  title         = {{A Foundation for Gravitational-Wave Population Inference within the LISA Global Fit}},
  eprint        = {2604.03390},
  archivePrefix = {arXiv},
  primaryClass  = {astro-ph.IM},
  year          = {2026}
}

@article{Antonelli2021,
  author  = {Antonelli, Andrea and Burke, Ollie and Gair, Jonathan R.},
  title   = {{Noisy neighbours: inference biases from overlapping gravitational-wave signals}},
  journal = {Mon. Not. R. Astron. Soc.},
  volume  = {507},
  number  = {4},
  pages   = {5069--5086},
  year    = {2021},
  doi     = {10.1093/mnras/stab2358},
  eprint        = {2104.01897},
  archivePrefix = {arXiv},
  primaryClass  = {gr-qc}
}

@article{CornishLittenberg2007FastGB,
  author  = {Cornish, Neil J. and Littenberg, Tyson B.},
  title   = {{Tests of Bayesian model selection techniques for gravitational wave astronomy}},
  journal = {Phys. Rev. D},
  volume  = {76},
  pages   = {083006},
  year    = {2007},
  doi     = {10.1103/PhysRevD.76.083006}
}

@article{Katz2022GBGPU,
  author  = {Katz, Michael L. and Danielski, Camilla and Karnesis, Nikolaos and Korol, Valeriya and Tamanini, Nicola and Cornish, Neil J. and Littenberg, Tyson B.},
  title   = {{Bayesian characterization of circumbinary substellar objects with LISA}},
  journal = {Mon. Not. R. Astron. Soc.},
  volume  = {517},
  number  = {1},
  pages   = {697--711},
  year    = {2022},
  doi     = {10.1093/mnras/stac2555},
  eprint        = {2205.03461},
  archivePrefix = {arXiv},
  primaryClass  = {astro-ph.EP}
}

@article{Marsat2021,
  author  = {Marsat, Sylvain and Baker, John G. and Dal Canton, Tito},
  title   = {{Exploring the Bayesian parameter estimation of binary black holes with LISA}},
  journal = {Phys. Rev. D},
  volume  = {103},
  number  = {8},
  pages   = {083011},
  year    = {2021},
  doi     = {10.1103/PhysRevD.103.083011},
  eprint        = {2003.00357},
  archivePrefix = {arXiv},
  primaryClass  = {gr-qc}
}

@article{Katz2020BBHx,
  author  = {Katz, Michael L. and Marsat, Sylvain and Chua, Alvin J. K. and Babak, Stanislav and Larson, Shane L.},
  title   = {{GPU-accelerated massive black hole binary parameter estimation with LISA}},
  journal = {Phys. Rev. D},
  volume  = {102},
  number  = {2},
  pages   = {023033},
  year    = {2020},
  doi     = {10.1103/PhysRevD.102.023033},
  eprint        = {2005.01827},
  archivePrefix = {arXiv},
  primaryClass  = {gr-qc}
}

@article{Husa2016PhenomD1,
  author  = {Husa, Sascha and Khan, Sebastian and Hannam, Mark and P{\"u}rrer, Michael and Ohme, Frank and Jim{\'e}nez Forteza, Xisco and Boh{\'e}, Alejandro},
  title   = {{Frequency-domain gravitational waves from nonprecessing black-hole binaries. I. New numerical waveforms and anatomy of the signal}},
  journal = {Phys. Rev. D},
  volume  = {93},
  number  = {4},
  pages   = {044006},
  year    = {2016},
  doi     = {10.1103/PhysRevD.93.044006}
}

@article{Khan2016PhenomD2,
  author  = {Khan, Sebastian and Husa, Sascha and Hannam, Mark and Ohme, Frank and P{\"u}rrer, Michael and Jim{\'e}nez Forteza, Xisco and Boh{\'e}, Alejandro},
  title   = {{Frequency-domain gravitational waves from nonprecessing black-hole binaries. II. A phenomenological model for the advanced detector era}},
  journal = {Phys. Rev. D},
  volume  = {93},
  number  = {4},
  pages   = {044007},
  year    = {2016},
  doi     = {10.1103/PhysRevD.93.044007}
}

@article{TintoArmstrong1999,
  author  = {Tinto, Massimo and Armstrong, J. W.},
  title   = {{Cancellation of laser noise in an unequal-arm interferometer detector of gravitational radiation}},
  journal = {Phys. Rev. D},
  volume  = {59},
  pages   = {102003},
  year    = {1999},
  doi     = {10.1103/PhysRevD.59.102003}
}

@article{TintoDhurandhar2021,
  author  = {Tinto, Massimo and Dhurandhar, Sanjeev V.},
  title   = {{Time-delay interferometry}},
  journal = {Living Rev. Relativ.},
  volume  = {24},
  number  = {1},
  pages   = {1},
  year    = {2021},
  doi     = {10.1007/s41114-020-00029-6}
}

@article{Prince2002,
  author  = {Prince, Thomas A. and Tinto, Massimo and Larson, Shane L. and Armstrong, J. W.},
  title   = {{LISA optimal sensitivity}},
  journal = {Phys. Rev. D},
  volume  = {66},
  pages   = {122002},
  year    = {2002},
  doi     = {10.1103/PhysRevD.66.122002}
}

@article{Vallisneri2005,
  author  = {Vallisneri, Michele},
  title   = {{Synthetic LISA: Simulating time delay interferometry in a model LISA}},
  journal = {Phys. Rev. D},
  volume  = {71},
  pages   = {022001},
  year    = {2005},
  doi     = {10.1103/PhysRevD.71.022001}
}

@article{ForemanMackey2013emcee,
  author  = {Foreman-Mackey, Daniel and Hogg, David W. and Lang, Dustin and Goodman, Jonathan},
  title   = {{emcee: The MCMC hammer}},
  journal = {Publ. Astron. Soc. Pac.},
  volume  = {125},
  number  = {925},
  pages   = {306--312},
  year    = {2013},
  doi     = {10.1086/670067}
}

@article{GoodmanWeare2010,
  author  = {Goodman, Jonathan and Weare, Jonathan},
  title   = {{Ensemble samplers with affine invariance}},
  journal = {Commun. Appl. Math. Comput. Sci.},
  volume  = {5},
  number  = {1},
  pages   = {65--80},
  year    = {2010},
  doi     = {10.2140/camcos.2010.5.65}
}

@misc{Zackay2018RelBin,
  author        = {Zackay, Barak and Dai, Liang and Venumadhav, Tejaswi},
  title         = {{Relative binning and fast likelihood evaluation for gravitational wave parameter estimation}},
  eprint        = {1806.08792},
  archivePrefix = {arXiv},
  primaryClass  = {astro-ph.IM},
  year          = {2018}
}

@misc{Cornish2010heterodyne,
  author        = {Cornish, Neil J.},
  title         = {{Fast Fisher matrices and lazy likelihoods}},
  eprint        = {1007.4820},
  archivePrefix = {arXiv},
  primaryClass  = {gr-qc},
  year          = {2010}
}

@article{ZhangWang2026RAA,
  author = {Zhang, Dingkai and Wang, He},
  title = {{Learning Instrumental Noise Profiles in Signal-Confusion Scenarios for Space-Based Gravitational-Wave Detectors}},
  journal = {Res. Astron. Astrophys.},
  year = {2026},
  doi = {10.1088/1674-4527/aeae0c}
}

@article{CutlerVallisneri2007,
  author = {Cutler, Curt and Vallisneri, Michele},
  title = {{LISA detections of massive black hole inspirals: Parameter extraction errors due to inaccurate template waveforms}},
  journal = {Phys. Rev. D},
  volume = {76},
  pages = {104018},
  year = {2007},
  doi = {10.1103/PhysRevD.76.104018},
  eprint = {0707.2982},
  archivePrefix = {arXiv},
  primaryClass = {gr-qc}
}

@misc{DallArmi2026Samsara,
  author = {Valbusa Dall'Armi, Lorenzo and Astorino, Gabriele and Buscicchio, Riccardo and Ricciardone, Angelo and Del Pozzo, Walter},
  title = {Global Fit Inference for {LISA} with {samsara++}},
  year = {2026}, eprint = {2611.17266}, archivePrefix = {arXiv}, primaryClass = {astro-ph.IM}
}

@misc{SartorMentasti2026Flow,
  author = {Sartor, Davide and Mentasti, Giorgio},
  title = {Joint Flow-Matching Posteriors for Overlapping {LISA} Galactic Binaries},
  year = {2026}, eprint = {2611.30872}, archivePrefix = {arXiv}, primaryClass = {astro-ph.GA}
}

@misc{Srinivasan2026TRUFFLE,
  author = {Srinivasan, Rahul and Copparoni, Lorenzo and Pitte, Chantal and Barausse, Enrico and Trotta, Roberto},
  title = {Low-Latency Alerts of Massive Black Hole Binaries in {LISA}},
  year = {2026}, eprint = {2611.26411}, archivePrefix = {arXiv}, primaryClass = {gr-qc}
}

@misc{Cuceu2026Simformer,
  author = {Cuceu, Iuliu and Christensen, Nelson and Lamberts, Astrid and Baghi, Quentin and Rondeel, Coen and Korsakova, Natalia},
  title = {Diffusing the assumptions: towards realistic {LISA} stochastic component separation with physics-aware simulation-based inference},
  year = {2026}, eprint = {2611.27848}, archivePrefix = {arXiv}, primaryClass = {gr-qc}
}

@article{Deng2025GeeMoo,
  author        = {Deng, Senwen and Babak, Stanislav and {Le Jeune}, Maude and Marsat, Sylvain and Plagnol, {\'E}ric and Sartirana, Andrea},
  title         = {Modular global-fit pipeline for {LISA} data analysis},
  journal       = {Phys. Rev. D},
  volume        = {111},
  number        = {10},
  pages         = {103014},
  year          = {2025},
  doi           = {10.1103/PhysRevD.111.103014},
  eprint        = {2501.10277},
  archivePrefix = {arXiv},
  primaryClass  = {gr-qc}
}

@article{Li2026FreeBin,
  author        = {Li, Ya-Nan and Li, En-Kun and Hu, Yi-Ming},
  title         = {Efficient Analysis of Numerous Galactic Compact Binaries via the Free-bin Scheme},
  journal       = {Phys. Lett. B},
  volume        = {883},
  pages         = {141127},
  year          = {2026},
  doi           = {10.1016/j.physletb.2026.141127},
  eprint        = {2611.27374},
  archivePrefix = {arXiv},
  primaryClass  = {gr-qc}
}

@misc{Houba2026SlotFlowGB,
  author        = {Houba, Niklas and Giarda, Giovanni and Piras, Davide},
  title         = {{SlotFlow-GB}: A Neural Framework for Trans-Dimensional Inference of Overlapping Galactic Binaries},
  year          = {2026},
  eprint        = {2611.26057},
  archivePrefix = {arXiv},
  primaryClass  = {astro-ph.IM}
}

@misc{Liang2026Foreground,
  author        = {Liang, Bo and Deng, Jinwen and Du, Minghui and Song, Hanlin and Fan, Xilong and Xu, Peng and Luo, Ziren and Shao, Lijing},
  title         = {Toward Solving the Galactic Foreground Problem in Gravitational-Wave Astronomy with Machine Learning},
  year          = {2026},
  eprint        = {2611.32800},
  archivePrefix = {arXiv},
  primaryClass  = {gr-qc}
}

@misc{Du2026CorrelatedForeground,
  author        = {Du, Minghui and Xu, Peng and Luo, Ziren},
  title         = {Correlated Galactic Confusion Foreground for the {LISA-Taiji-TianQin} Network and Its Impacts on Resolvable-Source Analysis},
  year          = {2026},
  eprint        = {2609.16477},
  archivePrefix = {arXiv},
  primaryClass  = {gr-qc}
}

@article{Weaving2024PyCBC,
  author        = {Weaving, C. R. and Nuttall, L. K. and Harry, I. W. and Wu, S. and Nitz, A. H.},
  title         = {Adapting the {PyCBC} pipeline to find and infer the properties
                   of gravitational waves from massive black hole binaries in {LISA}},
  journal       = {Classical and Quantum Gravity},
  volume        = {41},
  number        = {2},
  pages         = {025006},
  year          = {2024},
  doi           = {10.1088/1361-6382/ad134d},
  eprint        = {2306.16429},
  archivePrefix = {arXiv},
  primaryClass  = {astro-ph.IM}
}
\end{document}